\documentclass[aps,twocolumn,superscriptaddress,longbibliography,floatfix,nofootinbib]{revtex4-2}
\usepackage{nameref}
\usepackage[colorlinks=true,urlcolor=blue,citecolor=blue,allcolors=blue,hypertexnames=false]{hyperref} 
\usepackage{color}
\usepackage{amsmath}
\usepackage{esint}
\usepackage{amssymb}
\usepackage{braket}
\usepackage{bm}
\usepackage{graphicx}
\usepackage{tikz}
\usetikzlibrary{calc}
\usepackage{soul}
\usepackage{xcolor}
\usepackage{array}
\usepackage{booktabs} 
\usepackage{slashed}
\usepackage{upgreek}
\usepackage[normalem]{ulem} 
\usepackage{MnSymbol} 
\usepackage[capitalize,noabbrev]{cleveref} 
\usepackage{float}
\usepackage{glossaries}
\usepackage{siunitx}
\usepackage{physics}
\usepackage{cleveref}
\Crefname{equation}{Eq.}{Eqs.}
\Crefname{figure}{Fig.}{Figs.}
\Crefname{section}{Sec.}{Secs.}
\Crefname{appendix}{App.}{Apps.}
\AddToHook{cmd/appendix/before}{%
  \crefalias{section}{appendix}\crefalias{subsection}{subappendix}\crefalias{subsubsection}{subsubappendix}}
\glsdisablehyper 
\usepackage{cmds_new}

\renewcommand{\S}{\mathcal{S}}

\newacronym{LGT}{LGT}{lattice gauge theory}
\newacronym{VQE}{VQE}{\textit{variational quantum eigensolver}}
\newacronym{NISQ}{NISQ}{\textit{noisy intermediate-scale quantum}}
\newacronym{HEA}{HEA}{\textit{hardware-efficient ansatz}}
\newcommand{\WMI}{\affiliation{Walther-Meißner-Institut, Bayerische Akademie der Wissenschaften, 85748 Garching, Germany}}
\newcommand{\TUM}{\affiliation{Technical University of Munich, TUM School of Natural Sciences, Department of Physics, 85748 Garching, Germany}}
\newcommand{\MCQST}{\affiliation{Munich Center for Quantum Science and Technology (MCQST), 80799 Munich, Germany}}
\newcommand{\MPQ}{\affiliation{Max Planck Institute of Quantum Optics, 85748 Garching, Germany}}
\newcommand{\LMU}{\affiliation{Department of Physics and Arnold Sommerfeld Center for Theoretical Physics (ASC), Ludwig Maximilian University of Munich, 80333 Munich, Germany}}
\newcommand{\UDS}{\affiliation{Theoretical Physics, Saarland University, 66123 Saarbrücken, Germany}}
\newcommand{\ETL}{\affiliation{Ellerbrock Tech Ltda., Rua Rinaldo Franco de Camargo 1-88 Bauru, SP, Brazil}}
\newcommand{\QSHB}{\affiliation{Qnudsen Software HB, Kryddörtsvägen 34, 245 61 Staffanstorp, Sweden}}
\usepackage{orcidlink}
\newcommand{\orcidgiovannicataldi}{\orcidlink{0000-0002-9073-8978}}
\newcommand{\orcidjadhalimeh}{\orcidlink{0000-0002-0659-7990}}
\newcommand{\orcidlukasebner}{\orcidlink{0009-0005-5186-9042}} 
\newcommand{\orcidkaidixu}{\orcidlink{0000-0003-2184-0829}}
\begin{document}
\title{\texorpdfstring{Observation of string breaking in a minimal $2+1$D non-Abelian lattice gauge theory with dynamical matter on a fluxonium quantum computer}{Observation of string breaking in a minimal $2+1$D non-Abelian lattice gauge theory with dynamical matter on a fluxonium quantum computer}}

\author{K.~Liegener}\email{klaus.liegener@wmi.badw.de}\WMI
\author{F.~Kofler}\WMI\TUM
\author{G.~Cataldi\orcidgiovannicataldi}\MPQ\LMU\MCQST
\author{F.~Ellerbrock}\ETL
\author{K.~Xu\orcidkaidixu}\MPQ\LMU\MCQST
\author{L.~Ebner\orcidlukasebner}\MPQ\LMU\MCQST
\author{M.~Knudsen}\QSHB
\author{N.~Ata}\TUM
\author{J.~Schirk}\WMI\TUM
\author{N.~Bruckmoser}\WMI\TUM
\author{A.~Scoles}\WMI\TUM
\author{F.~Wallner}\WMI\TUM
\author{J.~Gr\"utzmacher}\WMI\TUM
\author{L.~Huang}\WMI\TUM
\author{M.~Zetzl}\WMI\TUM
\author{B.~Lienhard}\WMI\TUM\MCQST
\author{F.~A.~Roy}\WMI\MCQST\UDS
\author{C.~M.~F.~Schneider}\WMI\TUM
\author{J.~C.~Halimeh\orcidjadhalimeh}\email{jad.halimeh@lmu.de}\LMU\MCQST\MPQ
\author{S.~Filipp}\email{sfilipp@wmi.badw.de}\WMI\TUM\MCQST

\date{\today}
\begin{abstract}
Quarks are confined by gauge-flux strings that break when creating particle--antiparticle pairs becomes energetically favorable. 
Quantum simulators have realized string breaking in Abelian gauge theories, but for non-Abelian theories, relevant to the strong force, not yet with dynamical fermions and magnetic interactions together. 
Moreover, at common truncations a non-Abelian theory can resemble an Abelian one, and it is unclear whether a noisy device captures the difference. 
Here we prepare the ground state of an SU(2) lattice gauge theory with dynamical fermions, static charges, and a magnetic term on a single plaquette to map string breaking across the gauge and mass couplings, using six superconducting fluxonium qubits. 
This allows us to observe string breaking in two regimes: a level crossing protected by link-reflection symmetry enabled by the magnetic term, and a smooth crossover where electric energy dominates. 
To distinguish the physics of SU(2) from its Abelian $\mathbb{Z}_2$ counterpart, we identify a noise-robust observable: the magnitude of the magnetic energy grows during pair creation only for SU(2).
Although noise diminishes the signal, we experimentally demonstrate the correct behavior, which is inconsistent with the Abelian $\mathbb{Z}_2$ theory for any couplings. Utilizing the scaling potential of fluxonium-based quantum processors paves the way for probing string dynamics in large-scale, higher-dimensional non-Abelian lattice gauge theories on near-term quantum devices.
\end{abstract}

\maketitle
\section{Introduction}
Quarks are never observed in isolation. 
In quantum chromodynamics (QCD), the gauge flux between a quark and an antiquark forms a string whose energy grows linearly with their separation~\cite{Wilson1974}. 
It grows until creating a quark--antiquark pair from the vacuum becomes favorable and the string breaks into two hadrons, the elementary step of hadronization in high-energy collisions~\cite{Bauer2026hadronization,barata2024realtimedynamicshyperonspin}. 
In equilibrium, string breaking appears as a rearrangement of the ground state in the presence of two static charges, a hallmark of confinement with dynamical matter that Euclidean lattice computations have established for SU(2) gauge theories with matter fields and for QCD~\cite{Philipsen1998, Knechtli1998, Bali2005,PRXQuantum.5.037001,PRXQuantum.4.027001}. 
Real-time evolution and finite baryon density, however, are generally challenging for Monte Carlo methods, motivating simulations of lattice gauge theories (LGTs) in their Hamiltonian formulation~\cite{KogutSusskind1975} on quantum hardware, with collider-relevant lattice sizes, couplings, and gauge groups as the long-term goal~\cite{Bauer2023, DiMeglio2024, Halimeh2025review,halimeh2025quantumsimulationoutofequilibriumdynamics}.

Among the quantum processing units (QPUs) on which LGTs have been simulated, superconducting processors with transmon qubits are prominently featured~\cite{Klco2020,Atas2021,CiavarellaBauer2024,Mildenberger2025,Cochran2025,Cobos2025,Alexandrou2025,Ciavarella2025,Ciavarella2026,Stelea2026}. Beyond transmons, fluxonium qubits~\cite{Manucharyan2009} have matured rapidly, combining long coherence times with a large anharmonicity~\cite{Somoroff2023,Rower2024}. Their typically sub-GHz transition frequencies require active reset for initialization~\cite{Nguyen2022,Bao2022,Gebauer2020}, which keeps experimental cycle times short. High-fidelity single- and two-qubit operations have been demonstrated~\cite{Bao2022,Ding2023,Rower2024,Lin2025}, including entangling gates that remain stable without recalibration for weeks~\cite{Lin2025}. Building on these results, multi-qubit fluxonium processors have recently been developed, with experiments focusing on gate benchmarking and preparation of entangled states~\cite{Schirk2026,Zhan2026}. These experimental demonstrations put digital quantum simulation on fluxonium QPUs within reach, as long coherence times and high-fidelity gates support deep circuits, while short cycle times reduce the acquisition time needed to reach sufficient statistical precision.

On the established classical and quantum platforms, the simulation of LGTs has advanced rapidly. 
Tensor-network calculations have charted string breaking in $\mathbb{Z}_2$ and U(1) theories with matter in one and two spatial dimensions~\cite{Buyens2016, Borla2025, Cao2026,Artiaco:2025qqq,xu2025stringbreakingdynamicsglueball}. 
Experiments have progressed from pair creation and the building blocks of $2+1$D LGTs on a few qubits or qudits~\cite{Martinez2016, Meth2025} to confinement~\cite{Mildenberger2025} and string breaking, studied both in the ground state~\cite{GonzalezCuadra2025, Liu2024, Alexandrou2025, Azad2026, Crippa2026} and in real time~\cite{Cochran2025, De2024, Cobos2025, Xu2026, Joshi2026, Stelea2026}, including plaquette interactions.

The non-Abelian case is, however, qualitatively harder. 
Already in its simplest instance, an SU(2) gauge theory with fundamental fermions (two-color QCD, with its mesons and baryons~\cite{Kogut2000, verde2026nonabelianstringmeltingthermalization}), the gauge field itself carries charge, and the color of the matter must be combined with the incoming flux into a singlet at every lattice site, according to recoupling theory. 
Results from classical simulations on static SU(2) string breaking with dynamical fermions are few~\cite{Kuhn2015, Sala2018, Gupta2026}, and calculations in two spatial dimensions have only recently become feasible~\cite{Cataldi2024, Cataldi2026, Rouxinol2026,rouxinol2026neuralquantumstatesnonabelian}. 
On quantum hardware, SU(2) theories have been realized but so far either without matter~\cite{Klco2020, ARahman2022, Kavaki2024, Chen_2026} or in one dimension with matter~\cite{Atas2021, Than2025, Ilcic2026, Li2025, Kaji2026}. Likewise, string breaking for SU(2) has been observed only in real time: for heavy quarks in one dimension~\cite{Ciavarella2025}, for adjoint strings in pure gauge theories where gluons screen the charges~\cite{John2026}, and on a two-dimensional lattice~\cite{Ciavarella2026}. 
There, the fundamental string that confines quarks cannot break, as no matter screens it. 
Neither equilibrium string breaking in a non-Abelian theory nor the breaking of a fundamental string by dynamical fermions in the presence of the magnetic (plaquette) term has been simulated on quantum hardware.

Such simulations raise a question that Abelian experiments never face: how does one know that what was simulated is non-Abelian? At the lowest truncation of the gauge field, each link carries exactly the labels of a $\mathbb{Z}_2$ gauge theory~\cite{Yao2023, Ebner2024, Yao_2023b,M_ller_2023}. 
With fundamental matter, non-Abelian structure survives at the sites, but only in recoupling of color, i.e., in matrix elements and in the number of gauge-invariant states: an Abelian model with tuned couplings may reproduce the measured data~\cite{Barata_2026}, especially on a noisy device that attenuates every signal. 
Certifying the validity of a quantum simulation after the fact is a general challenge~\cite{Hauke2012, Kokail2019, Eisert2020}; here it calls for an observable that qualitatively separates the theory from its Abelian look-alike and is robust against noise. While in the literature certain observables were identified that for pure gauge theories behave differently over finite real-time evolution for Abelian and non-Abelian gauge groups~\cite{Ciavarella2026}, an immediate kinematical discriminator in the presence of dynamical matter is missing.

Here we address both gaps on a fluxonium-qubit-based quantum simulator. 
We prepare the ground state of the SU(2) Kogut--Susskind theory with dynamical staggered fermions, two static charges, and the magnetic term on a single plaquette---the minimal building block of two-dimensional lattices---at the lowest truncation $\jmax=\jonehalf$ using six coupled qubits~\cite{Schirk2026}. 
Using a shallow circuit with classically optimized parameters and an error-mitigation chain of readout correction, operator decoherence renormalization, and symmetry-based post-selection~\cite{Cai2023}, we measure the string-breaking transition as a function of the gauge coupling $g$ and mass coupling $m$. 
We observe that the magnetic term changes the nature of string breaking: its presence in the weak-coupling limit makes the symmetric superposition of the different paths along the plaquette
connecting the charges energetically preferable for the intact string. Yet, because the broken string is odd under the link reflection that exchanges them, the avoided crossing found without the magnetic term becomes a symmetry-protected level crossing.
Only at strong coupling are the broken and intact strings in the same symmetry sector, leading to a smooth crossover when varying $m$. 
We simulate both coupling regimes and, after error mitigation, experimentally resolve the transition between the same grid points as the exact solution at every coupling.

We further show that the experiment can distinguish SU(2) from its Abelian look-alike: the magnetic energy describes correlations of the gauge field, coupled to itself via Clebsch--Gordan recoupling, which is absent in Abelian theories. 
Even the $\mathbb{Z}_2$ theory obtained by restricting the gauge group to its center, with couplings tuned to the SU(2) model, might reproduce the matter content of the ground state within our experimental resolution, but not the correct magnetic energy, whose magnitude grows upon pair creation only for SU(2).
Noise attenuates the magnetic energy of the broken and of the intact string by similar factors: it can conceal in which direction its magnitude changes upon string breaking, but not reverse it.
Indeed, we measure a clear increase in
the magnetic energy before error mitigation.
Our results provide the equilibrium counterpart to recent real-time experiments on the string that confines quarks, and a criterion to verify that genuinely non-Abelian physics has been simulated, demonstrated on a noisy fluxonium-based quantum processor.

\section{The model}
\label{sec:model}

\begin{figure*}[ht]
    \centering
    \includegraphics[width=1\linewidth]{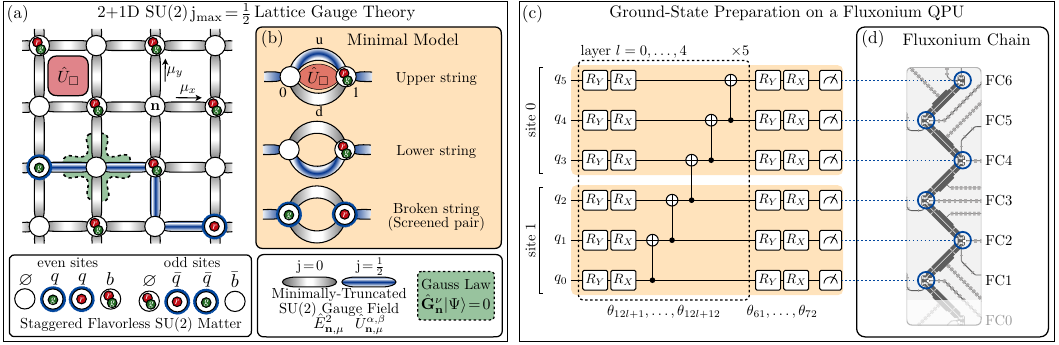}
    \caption{{\bf Simulating a minimal 2D string-breaking model for SU(2) on a fluxonium QPU.}
    (a)~SU(2) Yang--Mills LGT with staggered fermions in \cref{eq:H_lattice}, at the cutoff $\jmax=\jonehalf$: each link carries either no flux ($\spin=0$, gray) or the fundamental irrep ($\spin=\jonehalf$, blue), the plaquette operator $\plaq$ (red) generates the magnetic term, and Gauss's law, $\gaussG^{\nu}_{\vecsite}\ket{\Psi}=0$ with \cref{eq:gauss_generator}, holds at every site (green). Even sites host quarks and odd sites antiquarks: in the bare vacuum ($\varnothing$) even sites are empty and odd sites doubly occupied; a single fermion of color $\rla$ or $\gla$ is a quark $q$ (antiquark $\bar q$), and a doubly occupied even (empty odd) site is a baryon $b$ (antibaryon $\bar b$). The blue path is a string of fundamental flux between two singly occupied sites.
    (b)~Minimal model: a single plaquette whose dynamical sites $0$ (even) and $1$ (odd) are connected by the upper link $\lup$ and the lower link $\ldn$; the static external links of the string act as background charges with $\jbg=\jonehalf$. 
    Its three relevant configurations are the intact string along the upper link, $\ket{\strU}$, and along the lower link, $\ket{\strD}$, with the matter in the bare vacuum, and the broken string $\ket{\brk}$, in which a quark and an antiquark screen the background charges.
    (c)~Ground-state preparation on six qubits, three per dressed site ($q_5q_4q_3$ for site~$0$, $q_2q_1q_0$ for site~$1$), with the hardware-efficient ansatz of \cref{eq:HEA}: $\Nlay=5$ layers of $R_Y$ and $R_X$ rotations, each followed by a CX cascade $q_0\to q_1\to\dots\to q_5$, and a final rotation layer before readout.
    (d)~The qubits $q_0,\dots,q_5$ are realized by FC1--FC6 of a chain of seven fluxonium qubits coupled via lumped-element resonators~\cite{Schirk2026}, see \cref{app:hardware}.
    }
    \label{fig:model}
\end{figure*}
We consider the SU(2) Yang--Mills LGT coupled to flavorless dynamical matter \cite{Banuls2020, Cataldi2024, Cataldi2026} on a $2\!+\!1$D square lattice, whose sites $\vecsite\!=\!(\site[x],\site[y])$ are separated by the lattice spacing $\lspace$, while the link connecting two neighboring sites $\vecsite$ and $\siteplus_{k}$ along the direction $k\!\in\!\qty{x,y}$ is denoted by $(\genlink_{k})$.
With staggered fermions \cite{Susskind1977}, the model is governed by the Kogut--Susskind Hamiltonian \cite{KogutSusskind1975, Kogut1979}, which, in units of lattice spacing $\lspace=1$, reads:
\begin{equation}
\label{eq:H_lattice}
\begin{split}
\ham=&\hamhop\!+\!\hamM\!+\!\hamE\!+\!\hamB\\
=&\frac{1}{2}\sum_{\vecsite,k} \sum_{\alpha\beta}\qty[s_{\vecsite,k}\hpsi^{\dagger}_{\vecsite,\alpha}\NApara_{\vecsite,\latvec[k]}\hpsi_{\vecsite+\latvec[k],\beta}+\hc]\\
&\!+\!\mass\sum_{\vecsite}(-1)^{\site[x]+\site[y]}\Nop_{\vecsite}
\!+\!\frac{\gauge^2}{2}\!\!\sum_{\vecsite,k}\casimir_{\vecsite,\latvec[k]}\!-\!\frac{1}{\gauge^2}\!\!\sum_{\square}\qty[\plaq+\plaq*].
\end{split}
\end{equation}
The first term $\hamhop$ is the gauge-invariant hopping of the staggered fermion $\hpsi_{\vecsite,\alpha}$, a doublet in the fundamental irreducible representation (irrep) of SU(2) with color index $\alpha\!\in\!\{\rla,\gla\}\!\equiv\!\{+\tfrac12,-\tfrac12\}$, through the parallel transporter $\NApara_{\genlink}$.
The staggered phases are $s_{\vecsite,x}\!=\!-i$ along $x$ and $s_{\vecsite,y}\!=\!-(-1)^{\site[x]+\site[y]}$ along $y$.
The local matter basis is $\{\ket{0},\ket{\rla}\!=\!\hpsi^{\dagger}_{\rla}\ket{0},\ket{\gla}\!=\!\hpsi^{\dagger}_{\gla}\ket{0},\ket{2}\!=\!\hpsi^{\dagger}_{\rla}\hpsi^{\dagger}_{\gla}\ket{0}\}$, and $\Nop_{\vecsite}\!=\!\sum_{\alpha}\hpsi^{\dagger}_{\vecsite,\alpha}\hpsi_{\vecsite,\alpha}$ (in the second term $\hamM$) counts the fermions on site $\vecsite$, with eigenvalues $N_{\vecsite}\!\in\!\{0,1,2\}$. 
Even sites host quarks and odd sites antiquarks, so that the bare vacuum, which minimizes the mass term, has empty even and doubly occupied odd sites (see \cref{fig:model}(a)).
The gauge field on each link is expressed in the chromoelectric basis $\ket{\spin,\mL,\mR}$, where $\spin\!\in\!\mathbb{N}_0/2$ labels the irrep and $\mL,\mR\!\in\!\{-\spin,\dots,\spin\}$ the states at the left and right ends of the link. 
In this basis, the electric energy is diagonal and given by the quadratic Casimir, $\casimir\ket{\spin,\mL,\mR}\!=\!\spin(\spin\!+\!1)\ket{\spin,\mL,\mR}$, while the magnetic energy is given by the plaquette operator $\plaq\!
$ \cite{ZoharBurrello2015, Cataldi2026}. 
The system is then fully characterized by the gauge coupling $\gauge$ and the mass $\mass$, whose interplay controls whether the ground state prefers an intact or broken string.
Local SU(2) gauge transformations are generated by
\begin{equation}
\label{eq:gauss_generator}
\gaussG^{\nu}_{\vecsite}\!=\!\Big[\colorQ^{\nu}_{\vecsite}\!+\!\!\sum_{k=x,y}\big[\eleR^{\nu}_{\vecsite-\latvec[k],\latvec[k]}+\eleL^{\nu}_{\vecsite,\latvec[k]}\big]+\bgS[\vecsite]^{\nu}\Big]
\end{equation}
at each site, where, $\forall \nu\in\{x,y,z\}$, $\colorQ^{\nu}_{\vecsite}\!=
\!\sum_{\alpha\beta}\hpsi^{\dagger}_{\vecsite,\alpha}\spinmat[\nu]_{\alpha\beta}\hpsi_{\vecsite,\beta}$ is the color charge of the matter, with $\spinmat[\nu]\!=\!\sigma^{\nu}/2$, and $\eleR^{\nu}$ ($\eleL^{\nu}$) rotates the end of the link arriving at (leaving) site $\vecsite$.
Correspondingly, $\bgS[\vecsite]^{\nu}$ are the generators of a static background charge at site $\vecsite$, i.e., a static SU(2) multiplet in the irrep $\jbg$ \cite{Cataldi2026}.
For every physical state $\ket{\Psi}$, Gauss's law requires that at every site $\gaussG^{\nu}_{\vecsite}\ket{\Psi}\!=\!0$, which implies that the background charge, matter, and the gauge fields on the attached links fuse into an SU(2) singlet (see \cref{app:LGT}). 
\subsection{A minimal model}
A distinguishing feature between $1\!+\!1$D and $2\!+\!1$D is the presence of the magnetic term in \cref{eq:H_lattice}.
To demonstrate how its effect manifests for string breaking in a minimal toy model, we restrict our attention to a single plaquette (see \cref{fig:model}(b)). 
A static string enters the plaquette at an even site and leaves it at the neighboring odd site through two external links in the fundamental irrep; as these are kept static, they act on the two sites, which we label $0$ and $1$, as background charges with $\jbg\!=\!\jonehalf$.
We treat the plaquette links dynamically but freeze the matter at its two remaining sites in the bare vacuum, so it suffices to observe matter--antimatter creation on sites $0$ and $1$. 
Gauss's law at a frozen site enforces a Kronecker-$\delta$ between the irreps of its two links, so that the three lower links of the plaquette act as a single effective link. 
The effective model then consists of two sites connected by two links (see \cref{fig:model}(b): the upper link $\lup\!:0\!\to\!1$ and the lower link $\ldn\!:1\!\to\!0$), each carrying the electric energy of a single link. In this way, the minimal model is explicitly constructed to be symmetric with respect to the side of the plaquette on which the string breaks. This choice implies an additional link-reflection symmetry $\refl$, which we will use later on to deduce the qualitative properties of the string-breaking transition.

We work in the electric basis with cutoff $\jmax\!=\!\jonehalf$ \cite{Cataldi2024, Cataldi2026}, i.e., every link carries either no flux or the fundamental one. 
In terms of this gauge-invariant label, a link corresponds one-to-one to that of a $\mathbb{Z}_2$ LGT, although the full SU(2) multiplet and recoupling structure are kept at the sites.
Gauss's law is imposed locally with a \emph{dressed-site} formulation \cite{ZoharBurrello2015, Cataldi2024, Calajo2024, Cataldi2026}: each link is split into two rishons attached to its end sites \cite{Silvi2014}, and each site is combined with its background charge, its matter, and its rishons into a dressed site, whose gauge-invariant states are the singlets of $\jbg\!\otimes\!\jpsi\!\otimes\!\jin\!\otimes\!\jout$, with $\jpsi$ the irrep of the matter and $\jin$ ($\jout$) that of the incoming (outgoing) link.  
The two rishons of each link must carry the same irrep, a link constraint that we enforce energetically.

In the physical Hilbert space at $\Nop_0\!+\!\Nop_1\!=\!2$, which is nine-dimensional, three configurations are of interest (see \cref{fig:model}(b)): the intact string along the upper or the lower link, denoted as $\ket{\strU}$ or $\ket{\strD}$, with the matter in the bare vacuum, and the broken string $\ket{\brk}$, in which no link carries flux and each background charge is screened by one fermion. 
The remaining states are four flux loops, in which a fermion pair is accompanied by flux around the plaquette, and two strings dressed by a baryon--antibaryon pair (see \cref{app:LGT_encoding}).
As detailed in \cref{app:Analysis}, the model is symmetric under the link reflection $\refl$, which exchanges the two links. 
We note already at this stage that this establishes two symmetry sectors: a symmetric one ($\reflev\!=\!+1$), containing $\ket{\strP}\!=\!(\ket{\strU}+\ket{\strD})/\sqrt2$, and an antisymmetric one ($\reflev\!=\!-1$), containing $\ket{\strM}\!=\!(\ket{\strU}-\ket{\strD})/\sqrt2$ and $\ket{\brk}$.
Since $[\refl,\ham]\!=\!0$, the Hamiltonian does not mix the two sectors; therefore, $\refl$ can be exploited to mitigate noise on the quantum hardware, as we discuss in the following section.

\section{Experimental realization on a fluxonium QPU}
\label{sec:hardware}
Experiments were carried out on a superconducting device hosting seven fluxonium qubits~\cite{Manucharyan2009}, labeled FC$k$ with ${k \in \{0, \ldots, 6\}}$, of which six (FC1--FC6) were used. As shown in \cref{fig:model}(d), the qubits form a chain in a fluxonium--resonator--fluxonium architecture, with neighboring qubits coupled via lumped-element resonators~\cite{Schirk2026}. Their high impedance keeps the capacitive loading of the qubits small while enabling strong qubit--coupler interactions. In addition, their grounded geometry suppresses the residual static $ZZ$ coupling to a median of \SI{95(851)}{\hertz} (\cref{app:hardware}). 

The native gate set consists of arbitrary single-qubit gates and CZ gates, the latter implemented as resonator-induced phase gates driven solely by microwave pulses on the coupler resonators~\cite{Schirk2026}. This gate has the advantage that both the qubits and the couplers remain at fixed frequencies, requiring only a static flux bias. This avoids the calibration overhead associated with flux pulses~\cite{Hellings2025,Rol2020} and keeps the qubits at their flux sweet spots, where their transition frequencies are first-order insensitive to flux noise~\cite{Nguyen2019}. An automated bring-up and calibration sequence~\cite{Kofler2026} yields CZ gate fidelities around \SI{99}{\percent} as reported in~\cref{tab:gate_fidelities}.

The six-qubit chain can store the minimal model of \cref{sec:model} consisting of two dressed sites, each with seven gauge-invariant states at $\jmax=\jonehalf$, which we encode in a three-qubit register per site, as outlined in \cref{app:LGT_encoding}. To prepare the ground state of the system at the points of the $(\gauge,\mass)$ grid, with gauge coupling $\gauge\in[0.2,10]$ and fermion mass $\mass\in[0.1,100]$, we utilize a short hardware-efficient ansatz (HEA) \cite{Kandala2017}. Each entangling layer $\Ucx$ consists of a linear cascade of CX gates (compiled to the device-native CZ gates \cite{Schirk2026}) along the chain ($q_0\!\to\!q_1\!\to\!\dots\!\to\!q_5$), followed by single-qubit rotations $\Uyx(\thetav_i)=\bigotimes_{k=0}^{5}R_X(\theta_{i+7+k})R_Y(\theta_{i+1+k})$, whose $k$th factor acts on $q_k$, see \cref{fig:model}(c). 
For $\Nlay$ entangling layers, the full quantum circuit thus reads
\begin{equation}
\label{eq:HEA}
\begin{split}
\Uhea(\thetav)=&\Uyx(\thetav_{12\Nlay})\,\Ucx\,\Uyx(\thetav_{12(\Nlay-1)})\\
&\cdots \Ucx\,\Uyx(\thetav_{0}).
\end{split}
\end{equation}
In this work, we choose $\Nlay=5$, yielding $72$ optimization parameters and 25 two-qubit gates. 
The circuit parameters $\thetaopt$ are determined via gradient descent on a classical simulation, as in \cite{Farrell2024}, by minimizing the expectation value of $\ham$, such that
\begin{align}
\Uhea(\thetaopt)\ket{0} \equiv \gs,
\end{align}
with $\gs$ being the ground state of the Hamiltonian $\ham$ at couplings $(\gauge,\mass)$. 
Hence, the experiment prepares and measures a state and does not determine the circuit parameters $\thetaopt$ via a variational quantum search on the hardware~\cite{Peruzzo2014, Tilly2022}. However, when performing on the QPU a variational search with initial seed $\thetaopt$, the measured gradient at $\thetaopt$ is compatible with zero (see \cref{app:VQE}), i.e.\ also on the hardware the minimum is already attained at $\thetaopt$. 
This can be interpreted as noise which predominantly attenuates the cost landscape without displacing its minimum.

We obtain all observables by decomposing them into Pauli strings. 
We apply three error-mitigation steps in sequence (\cref{app:EM}): {\it Readout error mitigation (REM)} corrects readout errors using the single-qubit assignment matrices \cite{Bravyi2021}. 
The signal loss due to decoherence is quantified with classically computable reference circuits of the same gate layout and renormalized according to
{\it operator decoherence renormalization (ODR)} \cite{Urbanek2021,ARahman2022,Farrell2023,Farrell2024}. 
Finally, the symmetries of $\ham$ -- link constraint, particle number and link reflection $\refl$ -- are imposed by {\it post-selection (PS)} and symmetry verification \cite{BonetMonroig2018, McArdle2019, Cai2023}. 
We note already at this stage that decoherence attenuates the expectation value of every Pauli string, i.e.\ it drives off-diagonal observables toward zero, which becomes important for discriminating Abelian from non-Abelian physics below.

\begin{table}
\centering
\caption{Gate fidelities of the fluxonium chain FC1--FC6 during the grid run (simultaneous single-qubit randomized benchmarking (RB) and interleaved CZ RB).}
\label{tab:gate_fidelities}
\begin{tabular}{lS@{\hspace{2.5em}}lS}
\toprule
\multicolumn{2}{c}{single-qubit gates} & \multicolumn{2}{c}{two-qubit gates (CZ)} \\
qubit & \multicolumn{1}{c}{$\Fone$ [\%]} & pair & \multicolumn{1}{c}{$\Ftwo$ [\%]} \\
\midrule
FC1 & 99.950(2) & FC1--FC2 & 99.36(5) \\
FC2 & 99.903(3) & FC2--FC3 & 99.27(28) \\
FC3 & 99.937(1) & FC3--FC4 & 99.07(8) \\
FC4 & 99.810(6) & FC4--FC5 & 98.98(11) \\
FC5 & 99.981(1) & FC5--FC6 & 99.62(3) \\
FC6 & 99.990(1) &  &  \\
\bottomrule
\end{tabular}
\end{table}

\section{String-breaking coupling map}
\begin{figure*}
    \centering
    \includegraphics[width=1\textwidth]{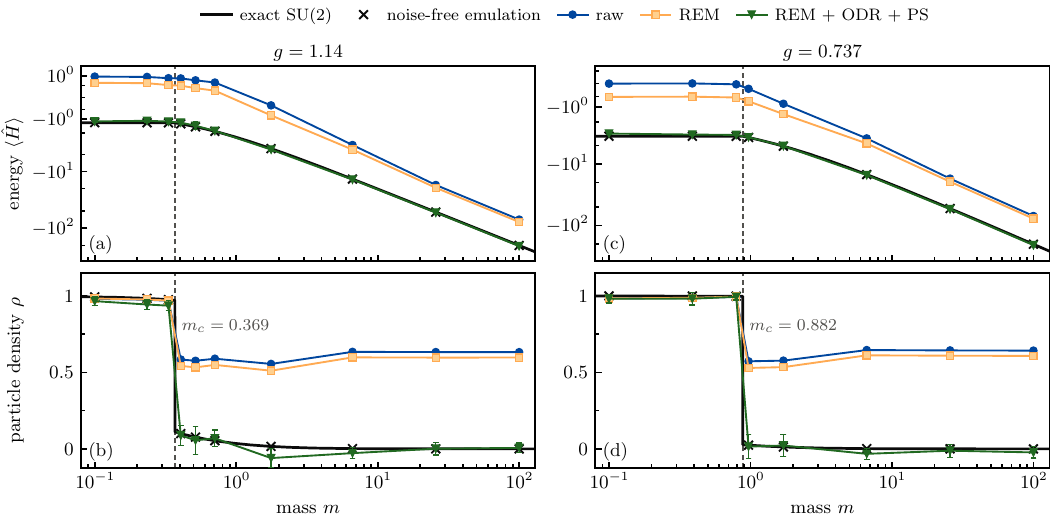}
    \caption{{\bf String breaking in a mass sweep on the QPU.}
    Expectation value of the energy $\avg{\ham}$ (a,~c) and particle density $\pdens$ (b,~d) in \cref{eq:particle_density} of the prepared ground state as functions of the mass coupling $\mass$, at $\gauge=1.14$ (a,~b) and $\gauge=0.737$ (c,~d).
    Hardware data are shown raw (blue circles), after REM (orange squares), and after REM\,+\,ODR\,+\,PS (green triangles); crosses mark the noise-free emulation of the prepared circuits, and black lines the exact SU(2) ground state.
    At the critical mass $\mass[c]$ (dashed vertical lines), with decreasing mass the particle density jumps from 0 (intact string) to 1 (broken string).
    Energies on an asinh scale: linear for $\abs{\avg{\ham}}<1$, logarithmic beyond.
    Error bars combine a shot bootstrap with a leave-one-reference-out cross-validation of the ODR fit (see \cref{app:EM}).
    } \label{fig:sweep_over_mass}
\end{figure*}
\begin{figure*}
    \centering
    \includegraphics[width=\linewidth]{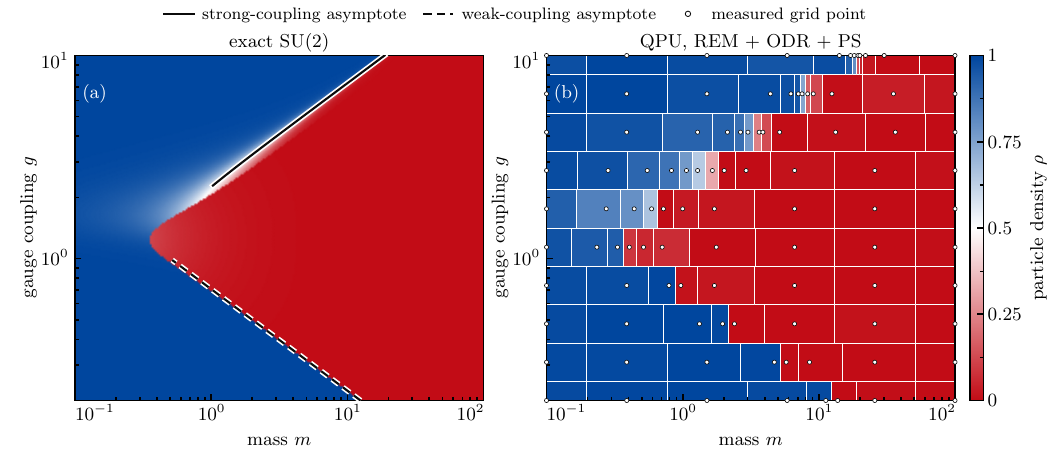}
    \caption{{\bf String-breaking coupling map, exact and on the QPU.}
    (a)~Exact particle density $\pdens$ of the ground state in the $(\mass,\gauge)$ plane, from the broken string ($\pdens=1$, blue) to the intact one ($\pdens=0$, red).
    Lines: asymptotes of the string-breaking line $\pdens=1/2$, \cref{eq:string_breaking_condition}, at strong coupling (solid) and at weak coupling (dashed).
    (b)~The same observable measured on the QPU after REM+ODR+PS at the $100$ grid points (white dots).
    The median deviation from the exact values over the grid is $0.017$.
    }\label{fig:2D_phase_diagram}
\end{figure*}

String breaking manifests itself in the matter content of the ground state. With staggered fermions, site $0$ hosts $\Nop_0$ quarks and site $1$ hosts $2-\Nop_1$ antiquarks. Denoting by $\occ{k}{n}$ the projector onto $\Nop_n=k$, we resolve this content into the meson and baryon densities \cite{Cataldi2026}
\begin{equation}
\label{eq:populations}
\pmes=\frac{1}{2}\sum_{n=0,1}\avg{\occ{1}{n}},\qquad \pbar=\frac{1}{2}\avg{\occ{2}{0}+\occ{0}{1}},
\end{equation}
i.e., the fractions of sites occupied by a single (anti)quark and by an (anti)baryon, respectively, and into the particle density
\begin{equation}
\label{eq:particle_density}
\pdens=\pmes+2\,\pbar=1+\tfrac12\avg{\Nop_0-\Nop_1},
\end{equation}
which counts the quarks and antiquarks per site. 
As expected, the particle density changes with increasing mass from the broken string ($\pdens=1$, i.e.\ $\avg{\Nop_0}=\avg{\Nop_1}=1$: one quark and one antiquark screen the background charges) to configurations where keeping the string intact is energetically more favorable ($\pdens=0$, i.e.\ site $0$ empty and site $1$ doubly occupied, equivalent to the absence of quarks and antiquarks).

By preparing the system's ground state on the quantum hardware at different coupling values $(\gauge,\mass)$, we can visualize string breaking by tracking $\pdens$. 
For example, we show in \cref{fig:sweep_over_mass} how, for fixed $\gauge=1.14$ and $\gauge=0.737$, the ground state of the system undergoes a visible transition at the critical masses $\mass[c]\approx 0.369$ and $\mass[c]\approx0.882$, respectively. 
While the total energy of the system $\avg{\ham}$ varies continuously and changes slope only at $\mass[c]$, the discontinuity in $\pdens$ clearly indicates the transition. 
This transition is already visible in the hardware data \emph{before} error mitigation (at the right position but with strongly reduced height) and is quantitatively reproduced when including REM, ODR and PS, after which $\pdens$ closely matches the exact SU(2) values (median deviation $0.017$ over all 100 grid points). 
In the minimal model presented here at $\jmax=\jonehalf$, $\pdens$ is already sufficient to identify the string-breaking condition \cite{Kuhn2015, Buyens2016}, which in terms of energy can be formulated as a crossing of the ground-state levels at small $\gauge$ and, at large $\gauge$, as the degeneracy of the broken and the antisymmetric string, i.e., $\pdens=1/2$ (see \cref{app:Analysis_crossover}).
Its dependence in terms of the critical mass $\mass[c](\gauge)$ on the gauge coupling $\gauge$ can asymptotically be computed as
\begin{equation}
\label{eq:string_breaking_condition}
\mass[c](\gauge)\simeq
\begin{cases}
\dfrac{1}{2\gauge^2}, & \gauge\ll1,\\[8pt]
\dfrac{3}{16}\,\gauge^2+\dfrac{1}{4\,\gauge^2}, & \gauge\gg1,
\end{cases}
\end{equation}
as derived in \cref{app:Analysis}.
Heuristically, it identifies, at fixed $\gauge$, the mass above which pair creation becomes more expensive than keeping the string, which costs additional energy due to $\hamE$ and $\hamB$ (see \cref{app:Analysis} for more details).

The condition $\mass[c](\gauge)$ is shown by its two asymptotes (black lines) in the heat map of $\pdens$ over the $(\mass,\gauge)$ plane in \cref{fig:2D_phase_diagram}. 
After error mitigation, the measured grid reproduces the exact map: for all values of $\gauge$ the crossing of $\pdens=1/2$ ($\avg{\Nop_0-\Nop_1}=-1$) lies between the same grid points as in the exact solution.
The map also shows that the transition takes two forms in the large- and small-$\gauge$ regimes, respectively. 
In the magnetic-dominated regime of small $\gauge$ there is a sharp transition with a discontinuous change in the matter content. 
However, in the electric-dominated regime of large $\gauge$, the transition is smoothed out. 
As we explain in \cref{app:Analysis}, this traces back to the Hamiltonian's symmetry sectors under the link reflection $\refl$: the intact string is $\refl$-even, whereas the broken string is $\refl$-odd.
For small $\gauge$, the symmetry sector in which the ground state lies actually changes when the breaking happens, making this a {\it symmetry-protected level crossing}. 
In contrast, at large $\gauge$, as the mass decreases, the ground state first changes symmetry sector before breaking the string becomes energetically favorable, leading to a smoothed-out transition caused by an avoided crossing of energy levels within the $\refl$-odd sector. 
Intuitively, these behaviors can be traced back to the presence of the magnetic term, i.e.\ a genuine 2D effect: in the $\gauge\to 0$ limit, the magnetic term dominates, and this operator moves the flux from one link to the other and thereby lowers the energy of the symmetric string $\ket{\strP}$, while raising that of the antisymmetric one, $\ket{\strM}$. 
As $\mass$ decreases, once matter creation becomes energetically favorable, the ground state must switch sectors abruptly. 
However, at large $\gauge$, where the magnetic term is negligible, there is no penalty for mixing string and broken states in the antisymmetric sector: $\alpha\ket{\strM}+\beta\ket{\brk}$. 
This superposition makes states with mostly antisymmetric intact-string configurations more favorable than purely symmetric states, making the breaking transition a smooth crossover.

The system has a minimum value of $\mass[c](\gauge)$ at which breaking occurs ($\mass[c]\approx0.35$ at $\gauge\approx1.2$), below which the string is broken at every coupling. 
However, its physical interpretation has -- for small values of $\gauge$ -- to be reconciled with the irrep cutoff $\jmax=\jonehalf$: for $\gauge\to 0$, the magnetic term dominates and requires a much larger $\jmax$ to be resolved. 
Hence, the transition at low $\gauge$ must not be interpreted as a prediction of full SU(2) Yang--Mills theory. 
Instead, it should be considered as the prediction of a toy model that restricts the gauge-invariant label of each link to $\spin\in\{0,\jonehalf\}$, in one-to-one correspondence with the two electric states of a $\mathbb{Z}_2$ LGT, albeit still keeping the full SU(2) multiplet and recoupling structure.

\section{Abelian versus non-Abelian discriminator}
\begin{figure}[ht]
    \centering
    \includegraphics[width=\columnwidth]{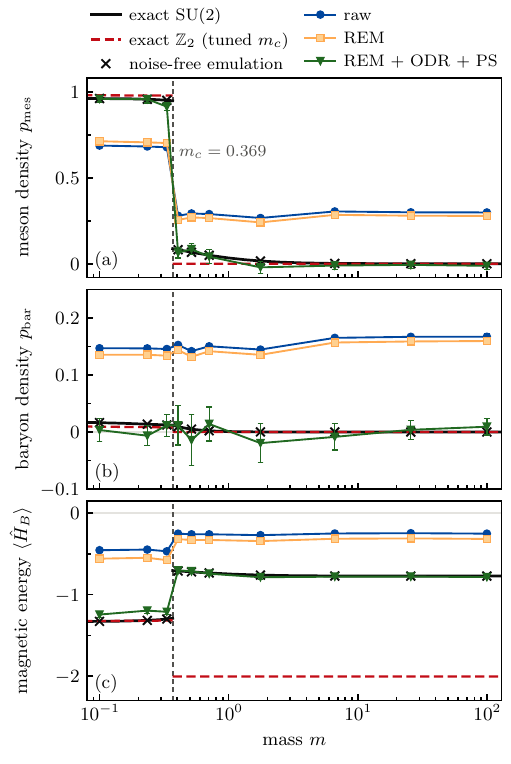}
    \caption{{\bf Abelian versus non-Abelian discriminator at $\gauge=1.14$.}  
    (a)~Meson density $\pmes$ (one fermion on a site), (b)~baryon density $\pbar$ (doubly occupied even site or empty odd site), in \cref{eq:populations}, and (c)~magnetic energy $\avg{\hamB}$ along a mass sweep: hardware data (raw, REM, REM+ODR+PS), noise-free emulation (crosses) and exact SU(2) ground state (black), as in \cref{fig:sweep_over_mass}. 
    Dashed red: exact ground state of a $\mathbb{Z}_{2}$ LGT with two fermion species, its couplings tuned to the same critical mass $\mass[c]=0.369$ (dashed vertical line) and to the same hopping and magnetic energies at $\mass[c]/2$. 
    The densities in (a,~b) cannot tell the two theories apart, whereas the magnetic energy (c) can: when the intact string replaces the broken one at $\mass[c]$, its magnitude grows in the $\mathbb{Z}_{2}$ theory, for any couplings, but drops in SU(2).}
    \label{fig:matter_hopping}
\end{figure}

The fact that the non-Abelian model considered here shares heuristic similarities in the string-breaking physics with a facsimile $\mathbb{Z}_2$ gauge theory with two fermionic matter species (\mbox{\cref{app:Z2}}) triggers the immediate question whether the data presented so far could equally stem from an Abelian model. 
$\mathbb{Z}_2$ LGTs with dynamical matter have in 2D already been carefully investigated and simulated on quantum hardware \cite{Borla2025, Cochran2025, Xu2026}, but the relation of a two-species model to SU(2) LGT has been largely left unexplored. 
We construct a $\mathbb{Z}_2$ counterpart of our model by restricting the gauge group to its center, $\mathbb{Z}_2\subset$ SU(2), while keeping the graph, the static charges, the two fermion components (now two matter species) and the form of the Hamiltonian (\cref{app:Z2}). 
One may ask whether the standard observables of the theory actually behave differently for the quantization of both groups and whether one can actually verify -- in a way which is {\it robust against noise} -- that a non-Abelian theory has been simulated. 
Taking the viewpoint of an experimenter who does not know which gauge group is realized, we determine the coupling parameters from the measured observables. 
Hence, a robust discriminator needs to work even in a setting where, e.g., the critical mass of the string breaking $\mass[c,\mathbb{Z}_2]$ in $\mathbb{Z}_2$ agrees with that of SU(2) at each given $\gauge$. 
As shown in \cref{fig:matter_hopping}(a,b), the meson and baryon densities $\pmes$ and $\pbar$ of \cref{eq:populations} behave qualitatively similarly for SU(2) and its center and, within the experimental accuracy of the available noisy intermediate-scale quantum (NISQ) hardware, are insufficient to serve as a discriminator between the two models. 

However, as shown in \cref{fig:matter_hopping}(c), the magnetic energy $\avg{\hamB}$ suffices as a gauge-invariant, qualitatively meaningful and robust discriminator: for $\mathbb{Z}_2$, the pair creation upon decreasing $m$ at fixed $g$ reduces the magnitude of the magnetic energy, for any choice of the couplings (\cref{app:Z2_discriminator}). 
In contrast, SU(2) does not feature the same mechanism at weak coupling, and the magnitude instead increases upon pair creation. 
This distinction between SU(2) and $\mathbb{Z}_2$ traces to the recoupling structure of the dressed sites (see \cref{app:LGT}). 
$\plaq$ inserts a closed loop of flux $\spin=\jonehalf$ around the plaquette, which at each vertex has to be recoupled with whatever is attached there. 
If the string is broken, the static charge and the fermion form a singlet, the site is transparent and the loop is inserted with full amplitude: $\ket{\brk}$ resonates with the flux loop $\ket{\loopst{}}$ and gains magnetic energy. If the string is intact, the loop has to pass the open leg of the static charge and is recoupled with the flux $\spin=\jonehalf$ of the string. 
The two fluxes either annihilate, which moves the string to the other link, $\ket{\strU}\leftrightarrow\ket{\strD}$, or add up to $\spin=1$, which lies beyond the cutoff $\jmax=\jonehalf$, so that the string is moved with only half the amplitude with which the loop is created on the broken string. 
Creating the pair therefore lowers $\avg{\hamB}$, i.e.\ it increases the expectation value of the plaquette operator. 
For $\mathbb{Z}_2$, all irreducible representations are one-dimensional and fusion is unique, so the loop is inserted with the same amplitude whether or not a string ends at the site. 
What remains is the electric energy: moving the string between the two links costs nothing, so that $\ket{\strP}$ takes the minimal value of $\hamB$, whereas creating the flux loop on top of the broken string costs the electric energy of two links.

Importantly, the direction of this change is robust against incoherent noise: as all circuits share the same gate sequence, decoherence attenuates the magnetic energy on both sides of the transition by similar factors (\cref{app:EM_ODR}), which largely cancel in their ratio.
Accordingly, between the two grid points next to $\mass[c]$, the magnitude of the measured magnetic energy drops by about thirty standard deviations already before error mitigation.
For a $\mathbb{Z}_2$ theory to produce such data, the noise would have to attenuate the intact string at least about twice as strongly as the broken one, whereas the ODR reference factors on the two sides differ by at most about one third (see \cref{fig:odr_timeline}).
Mitigation then restores the exact values for the intact string, while the magnetic energy of the broken string remains about \SI{7}{\percent} too small in magnitude, which weakens the drop rather than producing it. 
In this way, the magnetic energy serves as a reliable probe to discriminate the system simulated on this device from its Abelian $\mathbb{Z}_2$ counterpart, in particular at weak coupling.

\section{Conclusion \& Outlook}
This work demonstrates that contemporary NISQ devices have matured sufficiently to resolve what distinguishes a non-Abelian LGT from its Abelian counterpart. To show this, we have for the first time realized experimentally static string breaking between static charges in a non-Abelian SU(2) LGT with fermionic matter and a magnetic term in a minimal 2D example.

To achieve these results, we used a superconducting qubit device, a platform that offers fast gates of at most \SI{160}{ns} as well as fast readout. 
Together with the fast active reset required for fluxonium qubits, this enables many measurement shots within a feasible wall-clock time, which becomes a limiting criterion for many other quantum computing platforms.
As a result, we can qualitatively resolve the coupling map, cross-check the string-breaking condition, and confirm it quantitatively by comparing with exact simulations. 
In the presence of the -- genuinely 2D -- magnetic term of the Kogut--Susskind Hamiltonian \cite{tian2025roleplaquettetermgenuine} and an irrep cutoff $\jmax=\jonehalf$, the system has a minimal critical mass below which no intact string exists, irrespective of the gauge coupling $\gauge$. 
The weak-to-intermediate and strong-coupling regimes feature string breaking as a symmetry-protected level crossing and as an avoided crossing, respectively. 
For quantitatively reliable predictions, we cleaned the raw data with error-mitigation methods, and access to the device's calibration and benchmarking data let us choose methods that address the dominant noise. 
This noise is predominantly incoherent, consistent with the small static $ZZ$ coupling (below \SI{1}{kHz}) reported for this architecture~\cite{Schirk2026}, and attenuates expectation values by factors that depend only weakly on the rotation angles and not on the Pauli type (\cref{app:EM_ODR}) -- the regime in which ODR is most accurate. 
In fact, the device quality and error mitigation sufficed to robustly demonstrate that the simulated system presents features that distinguish the SU(2) theory from its $\mathbb{Z}_2$ counterpart, by identifying the magnetic energy as a suitable discriminator: while the matter content of both can be brought into agreement, the magnitude of the magnetic energy grows upon pair creation only for SU(2), and since noise attenuates both regimes similarly, this is visible already in the unmitigated data.
As the magnetic correlations themselves serve as a discriminator, this further motivates implementing this interaction term in larger systems on real quantum hardware.
The present work establishes superconducting quantum processors based on fluxonium qubits as a viable tool for simulating lattice gauge theories. With higher connectivity~\cite{Schirk2026} and increased qubit numbers~\cite{Zhan2026}, physically meaningful predictions for QCD-like theories will come within reach if two extensions are realized. First, larger lattices: there, string breaking has been studied with tensor networks \cite{Kuhn2015, Gupta2026, Borla2025, Cataldi2026}, but static string breaking in a non-Abelian theory has not yet been realized on quantum hardware beyond a single plaquette. 
Second, reaching the $\gauge\to0$ regime requires a substantially larger irrep cutoff $\jmax$. 
In addition, on larger lattices, realizing the ground state on the quantum device becomes more demanding, and methods such as the hardware-efficient ansatz with classically pre-optimized parameters, used here, do not scale. 
At this point, integrating novel approaches such as ADAPT-VQE \cite{Grimsley2019, Farrell2024} and the systematic state-preparation protocol for SU(2) LGT \cite{Liegener2026} will become a necessary cornerstone.

\section*{Acknowledgments}
This work received financial support from the German Federal Ministry of Education and Research via the funding program `Quantum technologies -- from basic research to the market' under contract number 13N16188 (MUNIQCSC), from the Deutsche Forschungsgemeinschaft (DFG, German Research Foundation) via Germany's Excellence Strategy EXC-2111-390814868 `MCQST' as well as from the European Union via the EU Flagship on Quantum Technology HORIZON-CL4-2022-QUANTUM-01-SGA project 101113946 OpenSuperQPlus100. 
The research is part of the Munich Quantum Valley, which is supported by the Bavarian state government with funds from the Hightech Agenda Bayern Plus. G.C., K.X., L.E., and J.C.H.~acknowledge funding by the Max Planck Society, the Deutsche Forschungsgemeinschaft (DFG, German Research Foundation) under Germany's Excellence Strategy – EXC-2111 – 390814868, and the European Research Council (ERC) under the European Union's Horizon Europe research and innovation program (Grant Agreement No.~101165667)—ERC Starting Grant QuSiGauge. 
J.C.H.~acknowledges the hospitality of the Aspen Center for Physics, which is supported by National Science Foundation grant PHY-2210452, while this paper was being completed. This work is part of the Quantum Computing for High-Energy Physics (QC4HEP) working group.

\bibliography{references}
\appendix
\glsresetall
\section{Dressed-site formulation of the minimal model}
\label{app:LGT}
In this appendix, we collect the definitions underlying the model of \cref{sec:model} and detail its dressed-site formulation~\cite{Cataldi2024, Calajo2024, Cataldi2026} and its encoding into qubits.
\subsection{Gauge fields, matter, and background charges}
\label{app:LGT_kin}
A Yang--Mills theory \cite{YangMills1954} with gauge group SU(2) is formulated on the lattice in the Hamiltonian approach of Kogut and Susskind \cite{KogutSusskind1975, Kogut1979}, where time is kept continuous while space is discretized. Each link carries a gauge field, whose Hilbert space is spanned, by virtue of the Peter--Weyl theorem \cite{PeterWeyl1927}, by the chromoelectric basis $\ket{\spin,\mL,\mR}$ of \cref{sec:model} \cite{ZoharBurrello2015}. The gauge transformations at the left and right ends of the link are generated by $\eleL^{\nu}$ and $\eleR^{\nu}$, which act on $\mL$ and $\mR$, respectively~\cite{ZoharBurrello2015, Cataldi2026},
\begin{equation}
\label{eq:app_LR}
\begin{split}
\mel{\spin'\mL'\mR'}{\eleL^{\nu}}{\spin\mL\mR}&=\delta_{\spin\spin'}\,\spinmat[(\spin)\nu]_{\mL'\mL}\,\delta_{\mR'\mR},\\
\mel{\spin'\mL'\mR'}{\eleR^{\nu}}{\spin\mL\mR}&=\delta_{\spin\spin'}\,\delta_{\mL'\mL}\,\spinmat[(\spin)\nu]_{\mR'\mR},
\end{split}
\end{equation}
with $\spinmat[(\spin)\nu]$ the spin-$\spin$ matrices of $\mathfrak{su}(2)$, $[\spinmat[(\spin)\mu],\spinmat[(\spin)\nu]]=i\,\epsilon_{\mu\nu\lambda}\spinmat[(\spin)\lambda]$. The electric energy density is their quadratic Casimir, $\casimir=\sum_{\nu}(\eleL^{\nu})^2=\sum_{\nu}(\eleR^{\nu})^2$, while the parallel transporter $\NApara$ changes the irrep of the link by $\pm\jonehalf$, with matrix elements given by Clebsch--Gordan coefficients~\cite{ZoharBurrello2015, Cataldi2024}. 
Unlike in Abelian theories, the nonvanishing structure constants $\epsilon_{\mu\nu\lambda}$ lead to gauge-field self-interaction even in the absence of matter. For numerical purposes, we truncate each link to $\spin\le\jmax$. 
We stress that this truncation commutes with all gauge transformations and thus preserves gauge invariance. 
For $\jmax=\jonehalf$, the \emph{hardcore-gluon} truncation~\cite{Cataldi2024,Cataldi2026}, only the singlet $\ket{0}\equiv\ket{0,0,0}$ and the four states $\ket{\jonehalf,\mL,\mR}$ are kept per link; in terms of the gauge-invariant label $\spin\in\{0,\jonehalf\}$, this is isomorphic to the link Hilbert space of a $\mathbb{Z}_2$ gauge theory, however with the multiplet structure $\mL,\mR$ retained.

The matter transforms under the color charge $\colorQ^{\nu}_{\vecsite}$ of \cref{eq:gauss_generator}: the states $\ket{0}$ and $\ket{2}$ are color singlets and $\ket{\rla},\ket{\gla}$ form a doublet, i.e., the matter on a site carries the irrep
$\jpsi(N)=\tfrac12\,\delta_{N,1}$, with $N$ the eigenvalue of $\Nop$. 
In other words, $\jpsi$ is a derived quantity and the occupation $N$ is the only gauge-invariant matter label. 
A background charge is a static multiplet $\{\ket{\chi_{\mbg}}\}_{\mbg=-\jbg,\dots,\jbg}$ in the irrep $\jbg$, rotated by the generators $\bgS^{\nu}$; in the minimal model, it represents the static external link of the string at sites $0$ and $1$, with $\jbg=\jonehalf$ and states $\ket{\bgr},\ket{\bgg}$. 
Gauss's law is then solved site by site by the singlets of~\cite{Cataldi2026}
\begin{align}
\label{eq:app_singlets}
\jbg\otimes\jpsi\otimes\bigotimes_{\ell\ni\vecsite}\spin_{\ell},
\end{align}
where $\ell$ runs over the links attached to $\vecsite$.

Notice that, for $\mathbb{Z}_2$ or U(1), all irreps are one-dimensional, Gauss's law reduces to charge conservation, and every configuration of matter and flux admits at most one gauge-invariant state, irrespective of the quantum numbers at the site. 
Instead, for SU(2), the number of singlets in \cref{eq:app_singlets} depends on the irreps meeting at the site, and the action of $\NApara$ requires re-expanding the state in the singlet basis. 
This produces the recoupling coefficients ($6j$-symbols) in the matrix elements of $\hamB$ and $\hamhop$ -- see \cite{Liegener2026, Fragomeno2026} for explicit expressions in the pure gauge case -- and is the origin of the discriminator discussed in \cref{app:Z2}.

\subsection{Dressed-site basis and qubit encoding}
\label{app:LGT_encoding}
Several basis choices exist to implement the gauge fields \cite{Raychowdhury2020, Haase2021, BauerGrabowska2023, DAndrea2024, Zache2023}, but the electric basis is particularly well suited for observing string-breaking physics. 
Similarly, within the electric basis different choices for implementing Gauss's law are known \cite{ZoharBurrello2015, Raychowdhury2020, Davoudi2021, Ciavarella2021}, and we restrict our attention here to the {\it dressed-site formulation} \cite{ZoharBurrello2015, Cataldi2024, Calajo2024, Cataldi2026, Cataldi2026DFL}, where Gauss's law is solved at each site separately. 
Since $\eleL^{\nu}$ and $\eleR^{\nu}$ act only on $\mL$ and $\mR$, every link $\ell$ can be split into two rishons~\cite{Silvi2014}, attached to its initial and its final site, with states $\ket{0}$ ($\spin=0$) and $\ket{\rla},\ket{\gla}$ ($\spin=\jonehalf$, $m=\pm\jonehalf$). 
For $\jmax=\jonehalf$, the parallel transporter factorizes as~\cite{Cataldi2024} $\NApara_{\ell}=\tfrac{1}{\sqrt2}\,\rishon^{\alpha}_{\ell,{\rm L}}\big(\rishon^{\beta}_{\ell,{\rm R}}\big)^{\dagger}$, where $\rishon_{\ell,{\rm L}}$ ($\rishon_{\ell,{\rm R}}$) acts on the rishon of $\ell$ at its initial (final) site, and the two color components of the rishon operator read
\begin{align}
\label{eq:app_rishon}
\rishon^{\rla}&=\ket{0}\!\bra{\rla}+\ket{\gla}\!\bra{0},&
\rishon^{\gla}&=\ket{0}\!\bra{\gla}-\ket{\rla}\!\bra{0}.
\end{align}
Combining each site with its background charge, matter, and rishons, we obtain a dressed site~\cite{Cataldi2024}, on which Gauss's law becomes an internal constraint. 
The fermionic signs of the matter are handled by the gauge defermionization of Refs.~\cite{Ballarin2024, Cataldi2024}, which turns $\hamhop$ into a two-body operator between neighboring dressed sites, while $\hamB$ becomes a product of operators acting on the two rishons of each site of the plaquette.

In the minimal model, each site has one incoming and one outgoing link: $\ldn$ and $\lup$ at site $0$, $\lup$ and $\ldn$ at site $1$. Correspondingly, the Hamiltonian terms in \cref{eq:H_lattice} become
\begin{align}
    \label{eq:H_minimal}
    \hamhop&=-\frac{1}{2}\sum_{\alpha\beta}\Big[i\,\hpsi^{\dagger}_{0,\alpha}\NApara_{\lup}\hpsi_{1,\beta}+i\,\hpsi^{\dagger}_{1,\alpha}\NApara_{\ldn}\hpsi_{0,\beta}+\hc\Big],\nonumber\\
    \hamM&\!=\!\mass\big[\Nop_{0}\!-\!\Nop_{1}\big],\;\;
    \hamE\!=\!\frac{\gauge^{2}}{2}\big[\casimir_{\lup}\!+\!\casimir_{\ldn}\big],\;\;
    \plaq\!=\!\sum_{\alpha\beta}\NApara_{\lup}\Apara^{\beta\alpha}_{\ldn}.
    \end{align}
With the same hopping phase $-i$ on both links, a fermion encircling the plaquette acquires the phase $-1$, as do staggered fermions on any plaquette.

We label the states of a dressed site as $\ket{\chi_{\mbg}}\ket{m_{\rm in},q,m_{\rm out}}$, where $m_{\rm in}$ ($m_{\rm out}$) denotes the state of the rishon of the incoming (outgoing) link and $q\in\{0,\rla,\gla,2\}$ that of the matter \cite{Cataldi2026DFL}. 
For $\jmax=\jbg=\jonehalf$, the singlets among these $2\times3\times4\times3=72$ states span a seven-dimensional space,
\begin{align}
\ket{\dsite{1}}&=\tfrac{1}{\sqrt2}\big(\ket{\bgr}\ket{0,0,\gla}-\ket{\bgg}\ket{0,0,\rla}\big),\nonumber\\
\ket{\dsite{2}}&=\tfrac{1}{\sqrt2}\big(\ket{\bgr}\ket{\gla,0,0}-\ket{\bgg}\ket{\rla,0,0}\big),\nonumber\\
\ket{\dsite{3}}&=\tfrac{1}{\sqrt2}\big(\ket{\bgr}\ket{0,\gla,0}-\ket{\bgg}\ket{0,\rla,0}\big),\nonumber\\
\ket{\dsite{4}}&=\tfrac{1}{2}\ket{\bgr}\big(\ket{\rla,\gla,\gla}-\ket{\gla,\gla,\rla}\big)\nonumber\\
&\quad-\tfrac{1}{2}\ket{\bgg}\big(\ket{\rla,\rla,\gla}-\ket{\gla,\rla,\rla}\big),\nonumber\\
\ket{\dsite{5}}&=\tfrac{1}{\sqrt3}\big(\ket{\bgr}\ket{\gla,\rla,\gla}+\ket{\bgg}\ket{\rla,\gla,\rla}\big)\nonumber\\
&\quad-\tfrac{1}{2\sqrt3}\ket{\bgr}\big(\ket{\rla,\gla,\gla}+\ket{\gla,\gla,\rla}\big)\nonumber\\
&\quad-\tfrac{1}{2\sqrt3}\ket{\bgg}\big(\ket{\rla,\rla,\gla}+\ket{\gla,\rla,\rla}\big),\nonumber\\
\ket{\dsite{6}}&=\tfrac{1}{\sqrt2}\big(\ket{\bgr}\ket{0,2,\gla}-\ket{\bgg}\ket{0,2,\rla}\big),\nonumber\\
\ket{\dsite{7}}&=\tfrac{1}{\sqrt2}\big(\ket{\bgr}\ket{\gla,2,0}-\ket{\bgg}\ket{\rla,2,0}\big).
\label{eq:app_dressed_states}
\end{align}
In $\ket{\dsite{1}}$ and $\ket{\dsite{2}}$ ($\ket{\dsite{6}}$ and $\ket{\dsite{7}}$), the site is empty (doubly occupied), and the background charge forms a singlet with the flux on the outgoing or on the incoming link, respectively. In $\ket{\dsite{3}}$, a single fermion screens the background charge, and no flux is attached. In $\ket{\dsite{4}}$ and $\ket{\dsite{5}}$, a single fermion meets flux on both links: the background charge and the fermion are coupled to the irrep $\pi=0$ (singlet) or $\pi=1$ (triplet), and so are the two rishons. These two states span the only two-dimensional gauge-invariant space of the dressed site, since four doublets admit two independent singlets, whereas every other configuration of matter and flux admits at most one.

\begin{table}[b]
\caption{Dressed-site basis at $\jmax=\jbg=\jonehalf$, \cref{eq:app_dressed_states}, and its qubit encoding: fermion number $N$, irreps $(\jin,\jout)$ of the incoming and outgoing link, and irrep $\pi$ into which the background charge and the fermion are coupled.}
\label{tab:local_states}
\renewcommand{\arraystretch}{1.25}
\begin{ruledtabular}
\begin{tabular}{cccccl}
code word & state & $N$ & $(\jin,\jout)$ & $\pi$ & content\\
\hline
\texttt{101} & $\ket{\dsite{1}}$ & 0 & $(0,\tfrac12)$ & $\tfrac12$ & flux out\\
\texttt{110} & $\ket{\dsite{2}}$ & 0 & $(\tfrac12,0)$ & $\tfrac12$ & flux in\\
\texttt{010} & $\ket{\dsite{3}}$ & 1 & $(0,0)$ & 0 & screened charge\\
\texttt{011} & $\ket{\dsite{4}}$ & 1 & $(\tfrac12,\tfrac12)$ & 0 & singlet, flux through\\
\texttt{100} & $\ket{\dsite{5}}$ & 1 & $(\tfrac12,\tfrac12)$ & 1 & triplet, flux through\\
\texttt{000} & $\ket{\dsite{6}}$ & 2 & $(0,\tfrac12)$ & $\tfrac12$ & flux out\\
\texttt{001} & $\ket{\dsite{7}}$ & 2 & $(\tfrac12,0)$ & $\tfrac12$ & flux in\\
\texttt{111} & \multicolumn{5}{c}{unused}\\
\end{tabular}
\end{ruledtabular}
\end{table}

The dressed-site formulation is equivalent to the original LGT provided that the two rishons of each link carry the same irrep~\cite{Cataldi2026}, i.e., that the {\it link constraint}
\begin{align}
\label{eq:app_link_constraint}
\textstyle\sum_{\nu}\big(\eleL^{\nu}_{\ell}\big)^2=\sum_{\nu}\big(\eleR^{\nu}_{\ell}\big)^2
\end{align}
holds on every link $\ell$, where $\eleL^{\nu}_{\ell}$ ($\eleR^{\nu}_{\ell}$) acts on the rishon of $\ell$ at its initial (final) site. The advantage of this formulation is locality on the extended Hilbert space before implementing the link constraint. In the minimal model, the link-consistent products of two dressed sites with $\Nop_0+\Nop_1=2$ span the nine-dimensional physical Hilbert space,
\begin{align}
\ket{\strU}&=\ket{\dsite{1}}_0\ket{\dsite{7}}_1, & \ket{\strD}&=\ket{\dsite{2}}_0\ket{\dsite{6}}_1,\nonumber\\
\ket{\strBU}&=\ket{\dsite{6}}_0\ket{\dsite{2}}_1, & \ket{\strBD}&=\ket{\dsite{7}}_0\ket{\dsite{1}}_1,\nonumber\\
\ket{\brk}&=\ket{\dsite{3}}_0\ket{\dsite{3}}_1, & \ket{\loopst{\pi_0\pi_1}}&=\ket{\dsite{4+\pi_0}}_0\ket{\dsite{4+\pi_1}}_1,
\label{eq:app_physical_states}
\end{align}
with $\pi_0,\pi_1\in\{0,1\}$: the intact string along the upper and the lower link, the same strings dressed by a baryon on site $0$ and an antibaryon on site $1$, the broken string, in which each background charge is screened by one fermion, and four flux loops, in which the fermion pair is accompanied by flux on both links.

To numerically simulate the system, we must introduce a finite basis, which we do via the cutoff $\jmax=\jonehalf$. 
This implies a truncation error in the observed physics \cite{Ciavarella_2026}, especially in the regime of $\gauge\to 0$, so observations in this regime should be handled carefully. We encode the seven dressed-site states in a three-qubit register, as listed in \cref{tab:local_states}. 
We assign dressed-site states to qubit states using an optimization routine that minimizes the number of independent Pauli strings $\pauli_\alpha$ when decomposing each Hamiltonian part as $\ham_k = \sum_\alpha c_\alpha \pauli_\alpha$, with $c_\alpha\in\mathbb{R}$ and $\alpha$ running over all Pauli strings. 
This procedure acts on a single dressed site, so its cost depends only on the cutoff $\jmax$, not on the lattice size. 
We use the same assignment for both sites; the eighth code word \texttt{111} is not used, and $\ham$ has no nonvanishing matrix elements involving it.

As the tensor product of the two registers also contains states which violate the link constraint, we suppress those energetically by adding a penalty term to the Hamiltonian,
\begin{align}
\label{eq:app_penalty}
\hampenal&=\ham+\penstr\,\hampen,\nonumber\\
\hampen&=\sum_{\ell\in\{\lup,\ldn\}}\Big[\sum_{\nu}\big(\eleL^{\nu}_{\ell}\big)^2-\sum_{\nu}\big(\eleR^{\nu}_{\ell}\big)^2\Big]^2,
\end{align}
i.e., the squared difference between the Casimirs of the two rishons on each link. The choice $\penstr=(1+\gauge^2)^2/\gauge^2\ge4$ gives $\hampenal$ a ground state equivalent to the physical ground state $\gs$ for all couplings considered. 
On the hardware, noise populates unphysical bit strings; $\avg{\hampen}$ then measures constraint violation, and shots with $\hampen\neq0$ or $\Nop_0+\Nop_1\neq2$ are discarded in the post-selection of \cref{app:EM}.

\section{Hardware}
\label{app:hardware}
\begin{figure}
    \centering
    \includegraphics[width=1\columnwidth]{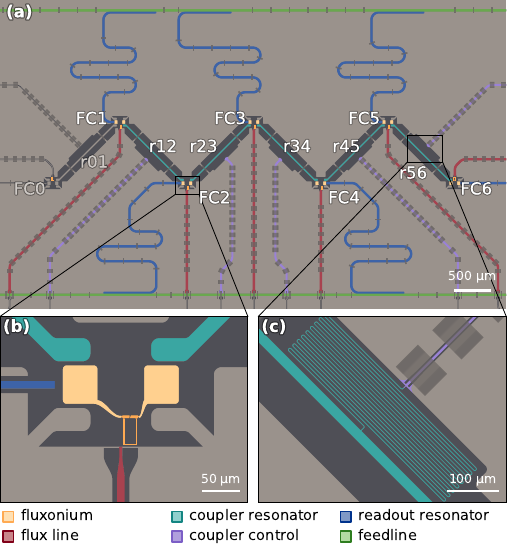}
    \caption{\textbf{Seven-qubit fluxonium QPU.} 
    \textbf{(a)}~Design layout of the chain FC0--FC6. Neighboring qubits are coupled via lumped-element resonators $r_{k, k+1}$. Each qubit has its own flux line and readout resonator, with the latter coupled to one of two feedlines. 
    \textbf{(b)}~Single fluxonium qubit, inductively coupled to its flux line and capacitively coupled to the readout resonator and both couplers. Unused coupling pads (gray cutouts) ensure equal capacitive loading of all qubits. 
    \textbf{(c)}~The lumped-element coupler resonator is inductively coupled to its drive line.}
    \label{fig:fluxonium_chain_layout}
\end{figure}

We use a chain of seven fluxonium qubits FC$k$ with $k\in\{0,\dots,6\}$ (\cref{fig:fluxonium_chain_layout}), of which six (FC1--FC6) are used for the application in the main text. Each fluxonium qubit FC$k$ is described by the Hamiltonian
\begin{align}
  H_{\mathrm{fl}, k} = 4 \EC\hat{n}_k^2 - \EJ\cos\hat{\varphi}_k
            + \frac{\EL}{2}\left(\hat{\varphi}_k - 2 \pi \frac{\Phi_\mathrm{ext}}{\Phi_0}\right)^2,
\end{align}
with the reduced charge and phase operators $\hat{n}_k$ and $\hat{\varphi}_k$. All qubits are flux-biased at the lower sweet spot, where the applied external flux is half a flux quantum, ${\Phi_\mathrm{ext} = 0.5 \Phi_0 }$. The charging, inductive, and Josephson energies $\EC$, $\EL$ and $\EJ$ are designed to be ${\EC/h = \SI{1.45}{GHz}}$, ${\EL/h = \SI{0.9}{GHz}}$ and ${\EJ/h = \SI{6.5}{GHz}}$ for all qubits, resulting in a target qubit frequency of ${\omega/2\pi \approx \SI{334}{MHz}}$ and anharmonicity $\alpha/ 2 \pi \approx \SI{5.4}{GHz}$.

Neighboring qubits are coupled in a fluxonium--resonator--fluxonium architecture~\cite{Schirk2026}, in which each pair FC$k$--FC$(k{+}1)$ shares a fixed-frequency, grounded lumped-element coupler resonator with resonator frequency $\omega_{\mathrm{r},k,k+1}$. Each qubit couples capacitively to its adjacent coupler resonators. Following the convention of Ref.~\cite{Schirk2026}, the design coupling strengths are ${J_{qr}/h = \qtyrange[range-phrase = -, range-units = single]{188}{233}{\MHz}}$, resulting in a residual static $ZZ$ interaction between neighboring qubits of {\qtyrange[range-units = single]{-196}{-95}{\hertz}}. We measured the residual static $ZZ$ coupling with joint amplification of $ZZ$ interaction (JAZZ) sequences~\cite{Ku2020,Shirai2023,Li2024}, repeating each sequence 30 times on both qubits of each coupled pair. Over all 300 sequences, the median is \SI{95(851)}{Hz}. Excluding the two measurements on FC4, whose coherence time $T_2^*$ is \SI{1.25(4)}{\micro\second},
 yields \SI{48(217)}{Hz} for the remaining 240 sequences. 

\paragraph*{Control and readout electronics.}
For pulse generation and acquisition, we use Zurich Instruments hardware with the LabOne~Q software framework. Each qubit is controlled by a single flux line that carries both the static flux bias and the single-qubit drive pulses, each generated on its own channel of one of three HDAWG arbitrary waveform generators and combined by a diplexer at the mixing chamber. The drive pulses are directly synthesized at the qubit frequencies of \qtyrange[range-phrase = --, range-units = single]{192}{699}{\MHz} with a sampling rate of \SI{2}{GSa/s}. For the two-qubit gates, five channels of an SHFQC drive the coupler resonators between FC1 and FC6 at \qtyrange[range-phrase = --, range-units = single]{7.17}{7.92}{\GHz}. We perform frequency-multiplexed readout with an SHFQA on two feedlines, one shared by FC1, FC3 and FC5 and the other by FC2, FC4 and FC6. The PQSC synchronizes all instruments and forwards the readout results from the SHFQA to the HDAWGs for active reset. The cryogenic wiring follows that of Ref.~\cite{Schirk2026}.

\begin{table*}
\centering
\caption{Device parameters of the seven-qubit fluxonium chain (FC0 was not used in this work). Qubit frequencies $\omega_k$, readout resonator frequencies $\omega_{\mathrm{ro},k}$, coupler resonator frequencies $\omega_{\mathrm{r},k,k+1}$, and coherence times $T_{1,k}$ and $T^*_{2,k}$ were measured in a separate characterization. Readout and gate fidelities
were measured directly after the calibration preceding the experiment. The assignment fidelity $\bar F_{\mathrm{r},k}=[P(0|0)+P(1|1)]/2$ is obtained from 8192 shots per prepared state, the single-qubit gate fidelity $\bar F_{1,k}$ from simultaneous single-qubit randomized benchmarking (RB) on FC1--FC6, and the CZ gate fidelity $\bar F_{2,k,k+1}$ from interleaved RB of the CZ gate between FC$k$ and FC$(k{+}1)$, with gate duration $t_{\mathrm{CZ},k,k+1}$. Numbers in parentheses are fit uncertainties in the last digit(s).}
\label{tab:device_parameters}
\begin{tabular}{rSSSSSS}
\toprule
Parameter & FC1 & FC2 & FC3 & FC4 & FC5 & FC6 \\
\midrule
$\omega_k/2\pi$ (MHz)      & 699 & 611 & 582 & 533 & 620 & 192 \\
$\omega_{\mathrm{ro},k}/2\pi$ (GHz) & 6.583 & 6.612 & 6.529 & 6.562 & 6.476 & 6.498 \\
$\omega_{\mathrm{r},k,k+1}/2\pi$ (GHz) & 7.170 & 7.917 & 7.191 & 7.800 & 7.210 \\
$T_{1,k}$ ($\mu$s)         & 393(27) & 457(29) & 443(25) & 430(18) & 515(30) & 245(5) \\
$T_{2,k}^*$ ($\mu$s)       & 95(4) & 62(8) & 71(3) & 1.25(4) & 75(3) & 88(2) \\
$\bar F_{\mathrm{r},k}$ (\%)        & 94.8(2) & 96.8(1) & 97.3(1) & 98.1(1) & 97.8(1) & 98.7(1) \\
$\bar F_{1,k}$ (\%)        & 99.950(2) & 99.903(3) & 99.937(1) & 99.810(6) & 99.981(1) & 99.990(1) \\
$\bar F_{2,k,k+1}$ (\%)    & 99.36(5) & 99.27(28) & 99.07(8) & 98.98(11) & 99.62(3) &  \\
$t_{\mathrm{CZ},k,k+1}$ (ns)& 128 & 160 & 40 & 40 & 64 &  \\
\bottomrule
\end{tabular}
\end{table*}

\paragraph*{Gates.}
For this experiment, we use the native gate set $\{R_X(\pi/2), R_Z(\phi), \mathrm{CZ}\}$. Single-qubit $R_X(\pi/2)$ gates are \SI{32}{ns} truncated Gaussian pulses with $\sigma = \SI{4}{ns}$, applied through the qubit flux line. $R_Z(\phi)$ gates are implemented as virtual frame changes with zero duration. Two-qubit CZ gates are realized as resonator-induced phase (RIP) gates~\cite{Cross2015, Paik2016, Rosenfeld2024} by applying a detuned microwave pulse to the coupler resonator of each pair. We chose a Derivative Removal for Annulment of Cavity-Hybridized Measurement Adiabats (DRACHMA) pulse shape~\cite{Jerger2026}, which returns the coupler to its initial state for the two qubit-state-dependent coupler resonances closest to the drive frequency. Depending on the qubit pair, gate durations range from \qtyrange[range-phrase = --, range-units = single]{40}{160}{\ns} (\cref{tab:device_parameters}). 

\paragraph*{Readout and reset.}
We use readout pulses with a length of \SI{1}{\micro\second} (\SI{1.5}{\micro\second} for FC1). Each shot begins with an active reset round on all six qubits~\cite{Schirk2026}, in which every qubit is measured and, if found in the excited state, returned to the ground state by a $\pi$ pulse. The shots are repeated at a fixed interval of \SI{50}{\micro\second} to reduce correlations between consecutive shots. This non-Markovian behavior can arise from readout-induced leakage~\cite{Bista2026,Hazra2025} or coupling to long-lived two-level systems~\cite{Spiecker2023, Gosling2026,Wallner2026}.

\begin{figure}
    \centering
    \includegraphics[width=1\columnwidth]{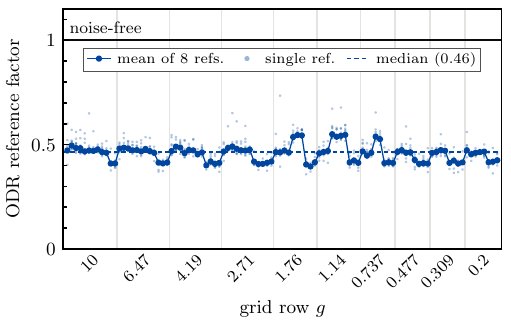}
    \caption{{\bf Signal loss across the grid.} 
    ODR reference factor of the $100$ grid points: measured over the ideal expectation value of the $Z$-type Pauli strings $\Z(s)$ on qubit subsets $s$ with $\abs{\avg{\Z(s)}_{\rm ideal}}\geq0.95$ (after REM) in the eight reference circuits of each point, averaged over the references (blue line, with its shot-bootstrap error) and for every single reference (light-blue dots); $1$ means no signal loss. 
    Points are ordered by grid row, from the largest to the smallest $\gauge$, and by increasing $\mass$ within a row; dashed line: median over the run, $0.46$.}
    \label{fig:odr_timeline}
\end{figure}

\paragraph*{Calibration and benchmarking.}
Directly before the experiment, we recalibrated all gates and the readout using an automated routine \cite{Kofler2026}, and no recalibration was performed during the experiment. We characterize the readout by its single-shot assignment fidelity $\bar F_{\mathrm{r},k}$, the single-qubit gates by simultaneous randomized benchmarking (RB), yielding $\bar F_{1,k}$, and all five CZ gates by interleaved randomized benchmarking (IRB), yielding $\bar F_{2,k,k+1}$. The qubit frequencies $\omega_k$, relaxation times $T_{1,k}$, and Ramsey coherence times $T^*_{2,k}$ were measured in a separate characterization run. All device parameters are summarized in \cref{tab:device_parameters}.
\paragraph*{Compilation and execution.}
The 72-parameter ansatz of the main text consists of five layers of single-qubit $R_Y$ and $R_X$ rotations on all qubits, each followed by a CX chain, and a final rotation layer (\cref{fig:model}(c)). We transpile it into the native gate set with a fixed gate order, such that every circuit consists of the same sequence of physical pulses. Each circuit contains 25 CZ gates, 194 $R_X(\pi/2)$ pulses for state preparation, 12 more for the measurement basis, and 316 virtual $R_Z$ rotations through which the variational angles $\thetaopt$ enter.
The state preparation lasts approximately \SI{3.1}{\micro\second}. The 90 parameter-dependent phases per circuit, including those setting the measurement basis, are updated on the controller between circuits. The pulse sequence therefore has to be compiled only once. 
The main observable determining our experimental efforts is the Hamiltonian $\ham$, which consists of 837 Pauli strings; we use 325 measurement settings to cover them in mutually commuting subsets. We combine up to eight measurement settings into a single pulse sequence compilation and measure them with 4096 shots each. To quantify the signal loss for ODR, we additionally measure eight reference circuits with 8192 shots each in one further acquisition. The 100 grid points shown in~\cref{fig:2D_phase_diagram} (900 parameter sets) took \SI{3.64}{h} in total, or $\SI{131.2(1.4)}{s}$ per point. About \SI{70}{s} of this was spent acquiring shots, with the rest being controller and communication overhead. To assess the stability of the device over the run, \cref{fig:odr_timeline} shows the ODR reference factor (the ratio of measured to ideal reference values) for all grid points $(\gauge, \mass)$ in the measurement order. While we observe no significant drift over the run, the median reference factor of 0.46 indicates noise that attenuates the measured expectation values, which we attribute mainly to incoherent gate errors and decoherence during the approximately \SI{3.1}{\micro\second} circuit. 

The experiments were carried out without recalibration, well within the $\approx\SI{8}{\hour}$ timeframe after which we typically observe degraded QPU performance due to frequency drifts of two-level systems~\cite{Klimov2024, Wallner2026}.

\section{Variational quantum eigensolver}
\label{app:VQE}
The \gls{VQE} \cite{Peruzzo2014, Kandala2017, Tilly2022} prepares the ground state of a Hamiltonian by means of the variational principle: a parametrized circuit $\hat{U}(\thetav)$ defines the cost function
\begin{align}
\label{eq:app_cost}
E(\thetav)=\bra{0}\hat{U}(\thetav)^\dagger \hampenal\,\hat{U}(\thetav)\ket{0}\;\ge\;E_0,
\end{align}
which is evaluated via the Pauli decomposition of $\hampenal$, while a classical optimizer updates $\thetav$ toward $\thetav^*={\rm argmin}_{\thetav}E(\thetav)$. Here, $\hampenal=\ham+\penstr\hampen$ is the qubit Hamiltonian in \cref{eq:app_penalty}, and $E_0$ is its lowest eigenvalue. 
As a circuit, we use the \gls{HEA} $\Uhea(\thetav)$ of \cref{sec:hardware}, shown in \cref{fig:model}(c), whose parameters are ordered layer by layer and, within each rotation layer, first the angles of the $R_Y$ and then those of the $R_X$ gates along the chain $q_0,\dots,q_5$. We stress that the \gls{HEA} is not gauge invariant, but it is the penalty term in $\hampenal$ which ensures that the minimum of \cref{eq:app_cost} lies in the physical Hilbert space.

Since the model is classically simulable, we determine $\thetaopt$ in a noise-free pre-optimization: we evaluate \cref{eq:app_cost} on the exact state vector with its exact gradient (adjoint method) and minimize it with L-BFGS-B \cite{Byrd1995}. 
To avoid local minima, we not only sample random candidates but also use the optimum at $(\gauge,\mass)$ as an initialization for neighboring values of $\mass$ and $\gauge$, sweeping in both directions and keeping the lowest energy. 
The procedure yields $\Uhea(\thetaopt)\ket{0}=\gs$ up to numerical precision for all grid points.

On the hardware, we tested whether an optimization starting from $\thetaopt$ further lowers the measured cost. 
We used both {\it simultaneous perturbation stochastic approximation} (SPSA) \cite{Spall1992,Kandala2017} and {\it adaptive moment estimation} (Adam) \cite{kingma2017adamm} as optimization methods, with SPSA performing better in the presence of noise. It iterates
\begin{align}
\label{eq:app_spsa}
\thetav^{(k+1)}&=\thetav^{(k)}-a_k\,G_k\,\vec\Delta_k,\nonumber\\
G_k&=\frac{E(\thetav^{(k)}+c_k\vec\Delta_k)-E(\thetav^{(k)}-c_k\vec\Delta_k)}{2c_k},
\end{align}
with the gradient estimate $G_k$ along a random direction $\vec\Delta_k\in\{\pm1\}^{\dim\thetav}$ and decaying gain sequences $a_k,c_k$. 
Thus, it requires only two cost evaluations per iteration, regardless of the number of parameters, and is robust to shot noise. We find on the device that the gradient of the measured cost at $\thetaopt$ is compatible with zero within the statistical uncertainty, i.e.\ the noise of the device predominantly attenuates the cost landscape instead of displacing its minimum. Consequently, there is no descent direction to follow, and all data in this work are taken at the unchanged parameters $\thetaopt$. 

\section{Error mitigation}
\label{app:EM}

The raw data are processed by three mitigation steps, applied in the order readout error mitigation (REM), operator decoherence renormalization (ODR) and post-selection (PS).

\subsection{Readout error mitigation (REM)}
\label{app:EM_REM}

During calibration, every qubit $q$ is prepared in $\ket{0}$ and $\ket{1}$ and measured, which yields its assignment matrix $A_q$ with entries 
\begin{align}
 (A_q)_{ij}=p({\rm measured}\ i\,|\,{\rm prepared}\ j)   \;.
\end{align}
The measured bit-string distribution $p_{\rm raw}$ of any circuit is then corrected with the inverse of their tensor product \cite{Bravyi2021},
\begin{align}
p_{\rm REM}=A^{-1}p_{\rm raw},\qquad A=\bigotimes_{q}A_q .
\end{align}
Expectation values of Pauli strings are evaluated linearly in $p_{\rm REM}$, while negative entries are clipped and the distribution is renormalized wherever required. By construction, REM in this form does not resolve correlated readout errors. 

\subsection{Operator decoherence renormalization (ODR)}
\label{app:EM_ODR}

Decoherence during the circuit attenuates the measured expectation values: for noise close to a Pauli channel, every Pauli string is damped by a factor which depends on the gate sequence, but only weakly on the rotation angles. Based on this assumption, ODR \cite{Urbanek2021,ARahman2022,Farrell2023,Farrell2024} quantifies this signal loss with reference circuits which are subject to the same noise, but whose ideal outcome is known. 

For every $(\gauge,\mass)$, we run $K=8$ reference circuits $\Uhea(\thetav^{(k)}_{\rm ref})$, where $\thetav^{(k)}_{\rm ref}$ is obtained from $\thetaopt$ by rounding its entries to multiples of $\pi/2$: all of them for $k=1$ and, for $k\ge2$, all but between one and ten randomly chosen entries, which keep their values; each reference is measured with 8192 shots. Thus, the references are classically computable, yet remain close to the science circuit. They are measured directly before the science circuits of the respective $(\gauge,\mass)$-grid point, so that drifts of the device are tracked as well. For every $Z$-type Pauli string $\pauli$ we fit
\begin{align}
\label{eq:app_odr_fit}
\avg{\pauli}^{(k)}_{\rm REM}=a_P\,\avg{\pauli}^{(k)}_{\rm ideal}+b_P,\qquad k=1,\dots,K,
\end{align}
and renormalize the science circuit accordingly,
\begin{align}
\label{eq:app_odr}
\avg{\pauli}_{\rm ODR}=\frac{\avg{\pauli}_{\rm REM}-b_P}{a_P}.
\end{align}
The slope $a_P$ is the attenuation factor of $\pauli$, while the offset $b_P$ captures non-unital contributions such as relaxation. To determine both reliably, the $K$ references are selected such that their ideal values spread over a wide range for as many strings as possible, so that \cref{eq:app_odr} interpolates rather than extrapolates. For $K=1$ and $b_P=0$ this reduces to the original form of ODR \cite{Urbanek2021,Farrell2023}, while the regression over several near-Clifford circuits is in the spirit of Clifford data regression \cite{Czarnik2021}.

The references are measured in the computational basis only. For a string $\pauli$ containing $\X$ or $\Y$, we use that the attenuation is found to depend on the support of $\pauli$ but not on its Pauli type, i.e.\ we set $a_P=a_{\Z({\rm supp}\,\pauli)}$ and $b_P=0$, with $\Z({\rm supp}\,\pauli)$ being the $Z$-type string on the same qubits. 

The error bars of all mitigated data combine two contributions,
\begin{align}
\label{eq:app_errtot}
\sigma^2_{\rm tot}=\sigma^2_{\rm shot}+\sigma^2_{\rm cv}.
\end{align}
Here, $\sigma_{\rm shot}$ is obtained from a bootstrap over the shots of the science and the reference circuits. $\sigma_{\rm cv}$ accounts for the fact that the noise is not identical for different circuits: for any diagonal observable $\obs$, each reference $k$ is mitigated with a fit, \cref{eq:app_odr_fit}, to the remaining $K-1$ references and compared with its known ideal value,
\begin{align}
\sigma^2_{\rm cv}(\obs)=\frac1K\sum_{k=1}^{K}\Big(\avg{\obs}^{(k)}_{{\rm ODR},\neg k}-\avg{\obs}^{(k)}_{\rm ideal}\Big)^2 .
\end{align}
We stress that this leave-one-out cross-validation has two limitations.
First, as the references are measured in the computational basis, $\sigma_{\rm cv}$ is directly available for diagonal observables only. 
For the magnetic energy in \cref{fig:matter_hopping}(c), we propagate the leave-one-out error of the $Z$-type string on the same support through the Pauli decomposition of \cref{eq:app_projector_estimator}, treating the strings as independent, whereas the off-diagonal contributions to $\avg{\ham}$ in \cref{fig:sweep_over_mass} carry $\sigma_{\rm shot}$ alone, which underestimates their total error. 
Second, \cref{eq:app_odr} is not constrained to the spectrum of the observable, so that the mitigated values may slightly over-correct, e.g.\ $\pdens<0$.

\subsection{Post-selection (PS)}
\label{app:EM_PS}
The physical ground state obeys the link constraint of \cref{eq:app_link_constraint}, with projector $\projlink$ onto the kernel of $\hampen$, lies in the sector $\Nop_0+\Nop_1=2$, with projector
\begin{align}
    \projN= \sum_{k=0}^{2}\occ{k}{0}\,\occ{2-k}{1}
    \,,
\end{align}
and is an eigenstate of the link reflection, $\reflev=\pm1$ (see \cref{app:Analysis}). The first two symmetries are diagonal in the computational basis and are verified on every bit string: with $\S$ denoting the set of bit strings fulfilling both,
\begin{align}
\avg{\obs}_{\rm PS}=\frac{\sum_{B\in\S}p(B)\,O(B)}{\sum_{B\in\S}p(B)}
\end{align}
for a diagonal observable $\obs$ with eigenvalue $O(B)$ on the bit string $B$, and $p(B)$ the weight of $B\in \S$ after REM and ODR. In contrast, $\refl$ permutes the bit strings up to signs, so that it can be verified on single shots only for those bit strings $B$ which $\refl$ maps onto themselves, $\refl\ket{B}=r_B\ket{B}$: since $\refl\gs=\reflev\gs$ implies $\braket{B}{\Omega_{\gauge,\mass}}=0$ for $r_B=-\reflev$, these shots are discarded.

To maximize the fraction of shots kept by post-selection, it must be noted that noise also redistributes weight {\it within} the symmetry sector, which no symmetry check detects. ODR, in contrast, removes the background inside the sector as well. Since it also subtracts the weight on the symmetry-violating bit strings, $p_{\rm ODR}$ is already supported in the sector, $\avg{\projPS}\approx1$: PS still sets the violating bit strings to zero, but thereafter merely acts as a final renormalization providing a moderate further gain. After ODR, for the grid measured in \cref{fig:2D_phase_diagram}, the weight inside the symmetry sector is $\avg{\projPS}=1.01$, i.e.\ PS changes the normalization by \SI{1}{\percent} only.

For off-diagonal observables all three symmetries are imposed with the projector $\projPS=\projlink\,\projN\,(1+\reflev\,\refl)/2$ via symmetry verification \cite{BonetMonroig2018,McArdle2019,Cai2023},
\begin{align}
\label{eq:app_projector_estimator}
\avg{\obs}_{\rm PS}=\frac{\avg{\projPS\obs\projPS}}{\avg{\projPS}},
\end{align}
where $\projPS\obs\projPS$ and $\projPS$ are decomposed into Pauli strings, all of which are covered by the experiment's measurement settings, as mitigated by \cref{eq:app_odr}. Also, we recall that symmetry verification does not reduce the shot count.

\section{Symmetry sectors and crossover physics}
\label{app:Analysis}
In this appendix, we define the link reflection $\refl$, decompose the physical Hilbert space of the minimal model into symmetry sectors, and explain why string breaking appears as a level crossing at weak and intermediate coupling but as a smooth crossover at strong coupling. All statements refer to $\jmax=\jonehalf$.

\subsection{Link reflection}
\label{app:Analysis_R}
The minimal model is mapped onto itself by exchanging its two links. Since $\lup\!:0\!\to\!1$ and $\ldn\!:1\!\to\!0$ are oriented oppositely, this exchange is accompanied by a reversal of orientation, which maps the initial (final) end of each link onto the final (initial) end of the other one. 
In the dressed-site basis, the resulting operator $\reflz$ exchanges the rishons of the incoming and outgoing links at both sites, while leaving the background charges and the matter untouched. 
On the states of \cref{eq:app_dressed_states}, it acts as
\begin{align}
\label{eq:app_R_exchange}
\ket{\dsite{1}}&\leftrightarrow\ket{\dsite{2}},\qquad \ket{\dsite{6}}\leftrightarrow\ket{\dsite{7}},\nonumber\\
\ket{\dsite{3}}&\mapsto\ket{\dsite{3}},\quad \ket{\dsite{4}}\mapsto-\ket{\dsite{4}},\quad \ket{\dsite{5}}\mapsto\ket{\dsite{5}},
\end{align}
since the two rishons are coupled antisymmetrically (to a singlet) in $\ket{\dsite{4}}$ and symmetrically (to a triplet) in $\ket{\dsite{5}}$. $\reflz$ is unitary and commutes with all gauge transformations. The electric part $\hamE$ and the mass term $\hamM$ are invariant under $\reflz$, and so is $\hamB$, since $\reflz$ maps $\plaq$ onto $\plaq*$. $\hamhop$, however, changes its sign: $\reflz$ maps the hopping term $i\,\hpsi^{\dagger}_{0,\alpha}\NApara_{\lup}\hpsi_{1,\beta}$ along $\lup$ onto $i$ times the Hermitian conjugate of the hopping term along $\ldn$, i.e.\ onto the negative of the corresponding term of $\hamhop$. This sign is compensated by $\hpsi_{1,\alpha}\mapsto-\hpsi_{1,\alpha}$, i.e.\ by the fermion parity of the odd site. Hence, we define the {\it link reflection}
\begin{align}
\label{eq:app_R}
\refl=(-1)^{\Nop_{1}}\,\reflz,\qquad \refl^2=1,
\end{align}
which commutes with each of $\hamE$, $\hamB$, $\hamhop$, and $\hamM$ separately and therefore with $\ham$ for all couplings $(\gauge,\mass)$. We stress that this requires both links to carry the same electric energy (\cref{sec:model}). 
If the lower path were assigned the electric energy of its three links, then $[\refl,\hamE]\neq0$ and the level crossing discussed below would turn into an avoided crossing. Consequently, the physical Hilbert space decomposes into the sectors $\reflev=\pm1$, which are not mixed by $\ham$.

From \cref{eq:app_physical_states,eq:app_R_exchange}, one finds
\begin{align}
\label{eq:app_R_states}
\refl\ket{\strU}&=\ket{\strD}, \qquad \refl\ket{\strBU}=\ket{\strBD}, \qquad \refl\ket{\brk}=-\ket{\brk},\nonumber\\
\refl\ket{\loopst{\pi_0\pi_1}}&=-(-1)^{\pi_0+\pi_1}\ket{\loopst{\pi_0\pi_1}}.
\end{align}
Hence, the sector $\reflev=+1$ is spanned by $\ket{\strP}$, $\ket{\strBP}$, $\ket{\loopst{01}}$, and $\ket{\loopst{10}}$, and the sector $\reflev=-1$ by $\ket{\brk}$, $\ket{\strM}$, $\ket{\strBM}$, $\ket{\loopst{00}}$, and $\ket{\loopst{11}}$, with $\ket{s'_\pm}=(\ket{\strBU}\pm\ket{\strBD})/\sqrt2$ in analogy to $\ket{s_\pm}$. In other words, the broken string shares its sector with the antisymmetric string, but not with the symmetric one.

\subsection{Effective three-level description}
\label{app:Analysis_3level}
The competition between the intact and the broken string is governed by the three states $\ket{\brk},\ket{\strU},\ket{\strD}$. On these, $\hamE$ and $\hamM$ are diagonal with
\begin{align}
\mel{\strU}{\hamE}{\strU}=\tfrac38\gauge^2,\qquad \mel{\strU}{\hamM}{\strU}=-2\mass,
\end{align}
and likewise for $\ket{\strD}$, while both vanish on $\ket{\brk}$. The plaquette operator moves the flux from one link onto the other,
\begin{align}
\label{eq:app_plaq_element}
\mel{\strD}{\hamB}{\strU}=-\frac{1}{\gauge^2}\quad\Rightarrow\quad \hamB\ket{s_\pm}=\mp\frac{1}{\gauge^2}\ket{s_\pm},
\end{align}
and the hopping removes the string by creating a quark--antiquark pair across the link carrying the flux,
\begin{align}
\label{eq:app_hop_element}
\mel{\strU}{\hamhop}{\brk}\!=\!-\mel{\strD}{\hamhop}{\brk},\quad \big|\mel{\strU}{\hamhop}{\brk}\big|\!=\!\frac{1}{2\sqrt2}.
\end{align}
Hence, the two ways of breaking the string interfere destructively in $\ket{\strP}$ and constructively in $\ket{\strM}$. In the basis $(\ket{\brk},\ket{\strM},\ket{\strP})$ and with a suitable phase of $\ket{\brk}$, the Hamiltonian thus reads
\begin{align}
\label{eq:app_three_level}
\ham\simeq\begin{pmatrix}0&\tfrac12&0\\[2pt] \tfrac12&\varepsilon+\gauge^{-2}&0\\[2pt] 0&0&\varepsilon-\gauge^{-2}\end{pmatrix},\quad \varepsilon=\tfrac38\gauge^2-2\mass,
\end{align}
i.e.\ the magnetic term lowers the symmetric string by $1/\gauge^2$ and raises the antisymmetric one by the same amount, while the hopping couples only the antisymmetric string to the broken one.

In fact, without the magnetic term, $\ket{s_\pm}$ would be degenerate in \cref{eq:app_three_level} and their splitting would be caused by $\hamhop$ alone, which lowers $\ket{\strM}$ more than $\ket{\strP}$. The magnetic term therefore selects $\ket{\strP}$ as the ground state of the intact string, and the symmetry $\refl$ then protects it from mixing with the broken string. 
The same holds for the Abelian model of \cref{app:Z2}, see \cref{fig:exact_models}(c,d).

\subsection{Flux loops}
\label{app:Analysis_loops}

The flux-loop states $\ket{\loopst{\pi_0\pi_1}}$ of \cref{eq:app_physical_states} carry flux on both links, with the background charge and the fermion at site $n$ coupled to the irrep $\pi_n\in\{0,1\}$. Under the link reflection, the two rishons of each site are exchanged, which is antisymmetric in the singlet and symmetric in the triplet, so that together with the fermionic sign of \cref{eq:app_R}, $\ket{\loopst{00}},\ket{\loopst{11}}$ belong to the sector $\reflev=-1$ and $\ket{\loopst{01}},\ket{\loopst{10}}$ to $\reflev=+1$, see \cref{eq:app_R_states}.

We note that $\hamB$ couples $\ket{\brk}$ to the flux loop with singlet coupling at both sites, $|\mel{\loopst{00}}{\hamB}{\brk}|=2/\gauge^2$, and $\hamhop$ couples the strings to the loop states with total weights
\begin{align}
\label{eq:app_loop_weights}
\sum_{\pi_0\pi_1}\big|\mel{\loopst{\pi_0\pi_1}}{\hamhop}{\strP}\big|^2&=\tfrac38,\nonumber\\
\sum_{\pi_0\pi_1}\big|\mel{\loopst{\pi_0\pi_1}}{\hamhop}{\strM}\big|^2&=\tfrac58.
\end{align}
The weight of $\ket{\strP}$ resides entirely in the loops $\ket{\loopst{01}}$ and $\ket{\loopst{10}}$, with singlet coupling at one site and triplet coupling at the other. Equivalently, the loop components of $\hamhop\ket{\strU}$ and $\hamhop\ket{\strD}$ are two vectors of equal norm with the normalized overlap $-\tfrac14$, which therefore do not cancel in $\ket{\strP}$. As we will see later, the first of the weights in \cref{eq:app_loop_weights} is absent in an Abelian theory, which is the origin of the discriminator of \cref{app:Z2}.

\subsection{Level crossing versus crossover}
\label{app:Analysis_crossover}

Since $[\refl,\ham]=0$, the lowest levels of the two sectors may cross. We denote the mass at which this happens by $\mass[\times](\gauge)$ -- the ground state lies in the sector $\reflev=-1$ for $\mass<\mass[\times]$ and in $\reflev=+1$ for $\mass>\mass[\times]$ -- and by $\mass[c](\gauge)$ the mass at which the string breaks, defined via $\pdens=1/2$. Whether the two coincide depends on the coupling and cannot be determined a priori.

{\it Weak coupling, $\gauge\ll1$.} Here the magnetic term dominates. More precisely, for $\mass\sim1/\gauge^2$ the leading part of the Hamiltonian is $\ham^{(0)}=\hamB+\hamM$, while $\hamhop=\mathcal{O}(1)$ and $\hamE=\mathcal{O}(\gauge^2)$ are perturbations. Defining $\ket{\brkt{\pm}}$ as the two superpositions of $\ket{\brk}$ and $\ket{\loopst{00}}$ with equal weights and $\hamB\ket{\brkt{\pm}}=\mp(2/\gauge^2)\ket{\brkt{\pm}}$, the spectrum of $\ham^{(0)}$ is for $\reflev=+1$:
\begin{align}
\label{eq:app_weak_spectrum1}
E_{\strP}&=\!-\gauge^{-2}\!-\!2\mass,&
E_{\strBP}&=\!-\gauge^{-2}\!+\!2\mass,&
E_{\loopst{01}}\!&=\!E_{\loopst{10}}\!=0
\end{align}
and for $\reflev=-1$:
\begin{align}
\label{eq:app_weak_spectrum2}
E_{\brkt{\pm}}&\!=\!\mp2\gauge^{-2},&
E_{\strM}&\!=\!\gauge^{-2}\!-\!2\mass,&
E_{\strBM}&\!=\!\gauge^{-2}\!+\!2\mass,&
E_{\loopst{11}}&=0.
\end{align}
The lowest energies of $\ham^{(0)}$ are $E_{\brkt{+}}$ and $E_{\strP}$. Their electric energies being equal, $\tfrac38\gauge^2$, the two levels cross at
\begin{align}
\mass[\times]\simeq\frac{1}{2\gauge^2}+\mathcal{O}(\gauge^2),
\end{align}
which is the weak-coupling line of \cref{eq:string_breaking_condition}. 
Because the two states lie in different sectors, no matrix element can open a gap. 
In other words, string breaking is a {\it symmetry-protected level crossing} with $\mass[\times]\equiv\mass[c]$.

{\it Strong coupling, $\gauge\gg1$.} Here the magnetic term is negligible, and for $\mass\sim\gauge^2$ the leading part is $\ham^{(0)}=\hamE+\hamM$, while $\hamhop=\mathcal{O}(1)$ and $\hamB=\mathcal{O}(\gauge^{-2})$ are perturbations. Close to $\varepsilon=0$, the states $\ket{\brk},\ket{s_\pm}$ are degenerate up to $\mathcal{O}(1)$ and separated from all others by $\mathcal{O}(\gauge^2)$, so that degenerate perturbation theory within them yields \cref{eq:app_three_level}. In this block, $\ket{\strM}$ hybridizes with $\ket{\brk}$ via \cref{eq:app_hop_element}.
The states $\ket{n}$ outside the block shift the energy of $\ket{k}$ at second order in $\hamhop$ by
\begin{align}
  \delta E_k=-\sum_{n}\frac{|\mel{n}{\hamhop}{k}|^2}{E_n-E_k}.
\end{align}
Here, $\ket{\brk}$ couples to the string with a baryon--antibaryon pair, $\ket{\strBM}$, with weight $\tfrac14$, and $\ket{\strM}$ to the loops $\ket{\loopst{00}},\ket{\loopst{11}}$ with weight $\tfrac58$, \cref{eq:app_loop_weights}, both at the energy $\tfrac38\gauge^2+2\mass\simeq\tfrac34\gauge^2$ above. Hence,
\begin{align}
\delta E_{\brk}=-\frac{1}{3\gauge^2},\qquad \delta E_{\strM}=-\frac{5}{6\gauge^2},
\end{align}
up to $\mathcal{O}(\gauge^{-4})$.

The energies of the broken and of the antisymmetric string are therefore $E_{\brk}=\delta E_{\brk}$ and $E_{\strM}=\varepsilon+\gauge^{-2}+\delta E_{\strM}$, and up to the constant $E_{\brk}$ the block reads
\begin{align}
\label{eq:app_D}
&\begin{pmatrix}0&\tfrac12\\[2pt] \tfrac12&-D\end{pmatrix},&
&D=E_{\brk}-E_{\strM}\!=\!2\mass-\tfrac38\gauge^2-\frac{1}{2\gauge^2},
\end{align}
where the magnetic term contributes $-1/\gauge^2$ and the virtual excitations (the baryon-dressed string for $\ket{\brk}$, the flux loops for $\ket{\strM}$) contribute $\delta E_{\brk}-\delta E_{\strM}=1/(2\gauge^2)$. The eigenvalues of the block are
\begin{align}
\lambda_\mp=-\frac{D}{2}\mp\frac12\sqrt{D^2+1},
\end{align}
i.e.\ the two levels do not cross, but approach each other up to the gap $1$ at $D=0$. The lower eigenstate is the lowest state of the sector $\reflev=-1$ and the ground state $\gs$ for $\mass<\mass[\times]$. Its particle density is the weight of $\ket{\brk}$,
\begin{align}
\label{eq:app_crossover}
\pdens\simeq\frac12\bigg(1-\frac{D}{\sqrt{D^2+1}}\bigg).
\end{align}
The string-breaking condition $\pdens=1/2$ is thus equivalent to $D=0$, i.e.\ it is satisfied at the mass $\mass[c]$ where the energies of the broken and antisymmetric strings coincide, $E_{\brk}=E_{\strM}$. From \cref{eq:app_D},
\begin{align}
\label{eq:app_mc_strong}
\mass[c](\gauge)=\frac{3}{16}\,\gauge^2+\frac{1}{4\gauge^2}+\mathcal{O}(\gauge^{-4}),
\end{align}
which is the strong-coupling line of \cref{eq:string_breaking_condition}.

\begin{figure}
    \centering
     \includegraphics[width=1\linewidth]{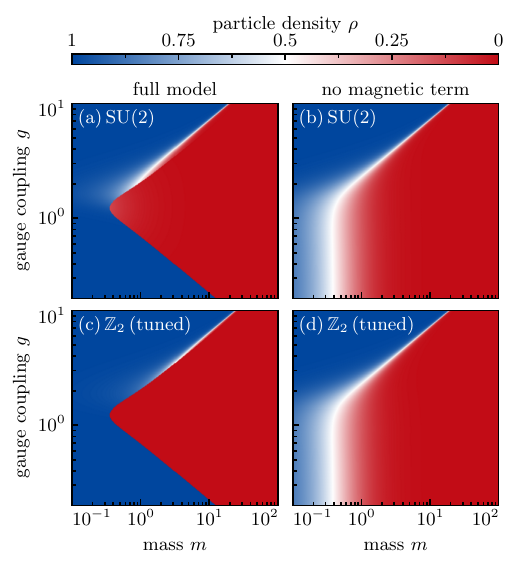}
    \caption{{\bf Role of the magnetic term.} Exact particle density $\pdens$ of the ground state in the $(\mass,\gauge)$ plane for SU(2) (a,~b) and for the $\mathbb{Z}_{2}$ LGT with two fermion species (c,~d), with the magnetic term (a,~c) and without it (b,~d).
    At every $\gauge$, the $\mathbb{Z}_{2}$ couplings are tuned to SU(2): in (c) to the same level crossing $\mass[\times]$ (equal to $\mass[c]$ for $\gauge\lesssim2$) and the same hopping energy at $\mass[\times]/2$; in (d), without the magnetic term, to the same mass of the $\pdens=1/2$ crossover and the same hopping energy at half of it.
    Without the magnetic term, both theories show a smooth crossover; with it, the transition becomes sharp at weak coupling and bends back, so that below $\mass\simeq0.35$ the string is broken at every coupling.}
    \label{fig:exact_models}
\end{figure}

\section{\texorpdfstring{$\mathbb{Z}_2$ model and discriminator}{Z2 model and discriminator}}
\label{app:Z2}
In this appendix, we define the Abelian model we compare against, explain how its couplings are tuned, and show why, among all observables considered, the magnetic energy $\avg{\hamB}$ is best suited to distinguish the two gauge groups.

\subsection{\texorpdfstring{The $\mathbb{Z}_2$ model}{The Z2 model}}
\label{app:Z2_model}
We obtain the Abelian counterpart of the minimal model by restricting the gauge group to its center, $\mathbb{Z}_2=\{\pm1\}\subset$ SU(2), while keeping everything else: the two sites with the links $\lup$ and $\ldn$, the two-component staggered fermions $\hpsi_{n,\alpha}$, $\alpha\in\{\rla,\gla\}$ -- which now play the role of two matter species -- and the static charges at both sites. Each link then carries a single qubit, on which the parallel transporter acts as $\NApara_{\ell}=\Sx_{\ell}\,\delta^{\alpha\beta}$, and whose flux $\hat F_{\ell}=(1-\Sz_{\ell})/2\in\{0,1\}$ is in one-to-one correspondence with the irreps $\spin\in\{0,\jonehalf\}$ of the SU(2) model at $\jmax=\jonehalf$. We assign to $F_{\ell}=1$ the Casimir of $\spin=\jonehalf$, $\casimir_{\ell}=\tfrac34\hat F_{\ell}$. 
The four parts of the Hamiltonian of \cref{eq:H_minimal} become
\begin{align}
\label{eq:app_Z2_parts}
\hamE&=\tfrac38\gauge^2\,\big(\hat F_{\lup}+\hat F_{\ldn}\big),\qquad \hamB=-\frac{4}{\gauge^2}\,\Sx_{\lup}\Sx_{\ldn},\nonumber\\
\hamhop&=\frac12\sum_{\alpha}\Big[\hpsi^{\dagger}_{0,\alpha}\big(\Sx_{\lup}-\Sx_{\ldn}\big)\hpsi_{1,\alpha}+\hc\Big],\nonumber\\
\hamM&=\mass\,\big(\Nop_{0}-\Nop_{1}\big),
\end{align}
where the factor $4$ in $\hamB$ stems from the color trace, $\plaq+\plaq*=4\,\Sx_{\lup}\Sx_{\ldn}$, and the relative sign in $\hamhop$ is the remnant of the opposite orientation of the two links after absorbing the phase $-i$ of \cref{eq:H_minimal} into $\hpsi_{1,\alpha}$. 
The Gauss constraint reduces to a parity condition which, in the presence of the static charges, reads
\begin{align}
\label{eq:app_Z2_gauss}
(-1)^{\hat F_{\lup}+\hat F_{\ldn}+\Nop_{n}+1}=1,\qquad n\in\{0,1\}.
\end{align}
As \cref{eq:app_Z2_gauss} does not constrain the species index, we further restrict to the singlet under global rotations of the two species. 
In the sector $\Nop_0+\Nop_1=2$ this leaves six states: the intact strings $\ket{\strU},\ket{\strD}$, the broken string $\ket{\brk}$, the strings $\ket{\strBU},\ket{\strBD}$ with a baryon--antibaryon pair and a {\it single} flux-loop state $\ket{\loopst{}}$, in contrast to the four states $\ket{\loopst{\pi_0\pi_1}}$ of SU(2), since all gauge-invariant spaces are one-dimensional (\cref{app:LGT_kin}). 
The link reflection of \cref{eq:app_R} is a symmetry as before, with sectors
\begin{align}
\label{eq:app_Z2_sectors}
\reflev=+1:&\quad \ket{\strP},\ \ket{\strBP},\nonumber\\
\reflev=-1:&\quad \ket{\brk},\ \ket{\loopst{}},\ \ket{\strM},\ \ket{\strBM}.
\end{align}
Hence, the Abelian model shares the configurations of matter and flux, the symmetry, and the form of the Hamiltonian with the SU(2) model, and differs in the recoupling coefficients and in the number of states per configuration (one loop state instead of four).

\subsection{Tuning the Abelian couplings}
\label{app:Z2_tuning}
From the perspective of an experimenter who does not know which gauge group is realized, the couplings in the total Hamiltonian must be determined from data.
To mimic this, we rescale the electric, the hopping and the magnetic parts of \cref{eq:app_Z2_parts} by three free factors, $\hamE\to c_{\rm E}\,\hamE$, $\hamhop\to c_{\rm hop}\,\hamhop$ and $\hamB\to c_{\rm B}\,\hamB$, which we fix for every $\gauge$ such that the $\mathbb{Z}_2$ model reproduces the SU(2) model as closely as possible in the observables accessible on both sides of the transition: namely, $\mass[\times]^{\mathbb{Z}_2}\!=\!\mass[\times]^{\rm SU(2)}$ and at $\mass\!=\!\mass[\times]/2$
\begin{align}
\label{eq:app_Z2_tuning}
\avg{\hamhop}_{\mathbb{Z}_2}&=\avg{\hamhop}_{\rm SU(2)},\quad\avg{\hamB}_{\mathbb{Z}_2}=\avg{\hamB}_{\rm SU(2)},
\end{align}
i.e.\ the position of the level crossing and the hopping and magnetic energy in the broken regime.

With these couplings, the diagonal observables of both models are hardly distinguishable for $\gauge\lesssim2$, where $\mass[\times]=\mass[c]$; see \cref{fig:exact_models}(a,c). At strong coupling, where string breaking in SU(2) is a crossover with $\mass[c]<\mass[\times]$, the $\pdens=1/2$ line of the tuned $\mathbb{Z}_2$ model lies about \SI{30}{\percent} higher in $\mass$. 
The agreement becomes even closer in the absence of the magnetic term ($\hamB=0$): re-tuning $(c_{\rm E},c_{\rm hop})$ to the position of the SU(2) crossover, the $\mathbb{Z}_2$ model reproduces $\pdens$ of the SU(2) model within $0.01$ in the whole $(\mass,\gauge)$ plane, see \cref{fig:exact_models}(b,d). 
In other words, the matter content cannot distinguish the two gauge groups.

\subsection{The magnetic discriminator}
\label{app:Z2_discriminator}
The difference between the two models resides in the recoupling coefficients, which enter the magnetic term. $\plaq$ inserts a closed loop of flux along the plaquette and thereby drives two processes: it creates the flux loop on top of the broken string, $\ket{\brk}\leftrightarrow\ket{\loopst{}}$, and it moves the intact string from one link to the other, $\ket{\strU}\leftrightarrow\ket{\strD}$.
For $\mathbb{Z}_2$, all representations are one-dimensional, and both processes have the same amplitude. 
Moving the string costs no electric energy, so that $\ket{\strP}$ belongs to the lowest eigenvalue of $\hamB$, $-4c_{\rm B}/\gauge^2$. 
As $\hamhop$ annihilates $\ket{\strP}$, it is the exact ground state for $\mass>\mass[\times]$, and $\avg{\hamB}_{\mathbb{Z}_2}$ takes its minimum in the whole string regime. 
The broken string, in contrast, mixes with $\ket{\loopst{}}$ only against the electric energy of two links and stays above this minimum. Hence $\avg{\hamB}_{\mathbb{Z}_2}$ drops at $\mass[\times]$ when the string forms. This is independent of the tuning in \cref{eq:app_Z2_tuning}, which only determines where the string regime begins and that $\avg{\hamB}$ of both models agrees in the broken regime.
For SU(2), the flux $\spin=\jonehalf$ inserted along the plaquette has to be recoupled with what it meets at the sites. 
On top of $\ket{\brk}$ the static charges are screened and the loop is created with weight one. 
On the intact string it is recoupled with the flux $\spin=\jonehalf$ of the string: the two annihilate with weight $\tfrac14$, which moves the string to the other link, and add up to $\spin=1$, absent at $\jmax=\jonehalf$, with weight $\tfrac34$. 
Therefore, $\plaq$ moves the string with only half the amplitude with which it creates the flux loop, and the lowest eigenvalues of $\hamB$ in the sectors of the intact ($\reflev=+1$) and of the broken string ($\reflev=-1$) yield
    \begin{align}
        \label{eq:app_Z2_HB_bounds}
        \avg{\hamB}&\geq-\frac{1}{\gauge^2}\;\begin{pmatrix}
            \text{intact}\\
            \text{string}
        \end{pmatrix}, &
        \avg{\hamB}&\geq-\frac{2}{\gauge^2}\;\;\begin{pmatrix}
            \text{broken}\\
            \text{string}
        \end{pmatrix}.
    \end{align}
For $\gauge\lesssim1.35$, where the broken string reaches $\avg{\hamB}<-1/\gauge^2$ at the level crossing, $\avg{\hamB}$ thus necessarily rises at $\mass[\times]$ when the string forms, opposite to $\mathbb{Z}_2$, see \cref{fig:matter_hopping}(c). 
This is why $\avg{\hamB}$ serves as a discriminator. 
\end{document}